\documentclass[11pt]{article}

\usepackage{rotating,amsmath,amssymb,amsthm,url}
\usepackage{color,tikz} 
\usepackage[margin=0.9in]{geometry}

\numberwithin{equation}{section}
\def\biglb{\big[\hspace*{-.7mm}\big[}
\def\bigrb{\big]\hspace*{-.7mm}\big]}

\def\openone{\leavevmode\hbox{\small1\kern-3.3pt\normalsize1}}
\def\diag{\mbox{diag\,}}
\def\const{\mbox{const\,}}
\def\im{\mbox{Im\,}}

\def\tr{\mbox{tr\,}}
\def\ad{\mbox{ad\,}}

\def\bbbone{I\!\!\!\!I}

\def\Res{\mathop{\mbox{Res\;}}\limits}

\def\q{{\boldsymbol q}}

\def\q{{\boldsymbol q}}

\def\btau{{\boldsymbol \tau}}
\def\brho{{\boldsymbol \rho}}

\newtheorem{theorem}{Theorem}
\newtheorem{remark}{Remark}
\newtheorem{lemma}{Lemma}

\begin{document}

\title{ MNLS and Generalized Fourier Transforms  for Constant Boundary Conditions}

\author{V. Gerdjikov$^{1}$,  R. Ivanov$^{2}$\\[5pt]
{\sl $^1$Institute of Mathematics and Informatics }\\
{\sl Bulgarian Academy of Sciences, 1113 Sofia, Bulgaria}\\
{\sl Email: vgerdjikov@gmail.com} \\
{\sl (corresponding author)}
\\[5pt]
{\sl $^2$School of Mathematics and Statistics, Technological University Dublin} \\
{\sl Grangegorman Lower, Dublin D07 ADY7, Ireland}\\
{\sl Email: rossen.ivanov@tudublin.ie}
\\[5pt]
}

\date{}
\maketitle

\begin{flushright}
 \begin{minipage}[h]{4.2in}
 \textcolor{blue}{\sl \qquad The paper is dedicated to the memory of Professor David Kaup, whose results  deeply affected
our scientific investigations.}
 \end{minipage}
\end{flushright}
\bigskip

\begin{abstract}
The Lax pair for the  MNLS describing spin 1 Bose-Einstein condensate proposed by Wadati et al. is associated to the symmetric C.I space $SP(4)/U(2)$.
 We construct the fundamental analytic solutions of the Lax operator $L$ with constant boundary conditions (CBC) and determine two minimal sets $\mathcal{T}_i$ of scattering data of $L$. We derive Wronskian relations, which allow us to introduce ``squared solutions" of $L$, which  map the potential $\ad_J^{-1}Q_x$ and its variation onto $\mathcal{T}_i$ and $\delta\mathcal{T}_i$ respectively.
Using the Green functions $G^\pm(x,y,t,\lambda)$ we prove the completeness relations for the ``squared solutions" and expand  $\ad_J^{-1}Q_x$ and $\ad_J^{-1}\delta Q$ over the squared solutions, i.e. we derive  generalized Fourier transforms.
 The recursion operator $\Lambda$,  for which the squared solutions are eigenfunctions, allows us to describe the hierarchy of MNLS with CBC.

\end{abstract}


\tableofcontents

\section*{List of the used abbreviations}
BEC: Bose-Einstein Condensate \\
CBC: Constant Boundary Conditions  \\
FAS: Fundamental Analytic Solution \\
GFT: Generalised Fourier Transform \\
MNLS: Multi-component Nonlinear Schr\"odinger Equation \\
NLEE: Non-Linear Evolution Equation \\
NLS: Nonlinear Schr\"odinger Equation \\
VBC: Vanishing Boundary Conditions  \\

\section*{List of the commonly used notations}

$A.III,$ $D.III,$ $C.I,$ $BD.I$  Hermitian symmetric spaces in Cartan classification \\ 
$\mathbb{C}_+$   The upper complex plane \\
$\mathbb{C}_-$   The lower complex plane \\
$E_{\alpha}, E_{\beta}, \ldots$  Weyl generators  of a simple Lie algebra \\
$\hat{S}^{\pm}, \hat{T}^{\pm}, \ldots$ The inverse matrices of ${S}^{\pm}, {T}^{\pm}, \ldots$ \\
$\langle \cdot , \cdot \rangle$  Cartan-Killing form of a Lie algebra.  \\
$\mathbb{Z}_h$   The cyclic group \\
$\alpha, \beta, \ldots$ Roots of a simple Lie algebra \\
$\delta(x),$  $\delta( \mathbf{r})$   Dirac delta-function \\
$\sigma_1, \sigma_2, \sigma_3$  Pauli's matrices  \\
$ \nabla ^2$  The Laplace operator \\

\section{Introduction}

\subsection{Physical aspects: Gas of Bose particles at zero temperature}

One of the most interesting features of the trapped Bose gases is that they are inhomogeneous.
This allows to investigate the physical phenomena not only in the momentum space, but also in the
configuration (coordinate) space, making the direct experimental observation of the condensate possible.

The theory of the Bose-Einstein Condensates (BEC) considers rarefied gases when the range of the atomic forces $r_0 \ll n^{1/3}$ where $n=N/V$ is the particle density of the gas that consists of $N$ particles in volume $V.$ It is also assumed that the so-called $s$-wave scattering length $a$ satisfies $|a| \ll n^{1/3}$ or $a n ^3 \ll 1.$ The fundamentals of the BEC theory are described, for example, in the monograph \cite{PS}. Experimentally gaseous BEC was first created using atoms in a single spin state of rubidium 87 ($^{87}$Rb) \cite{1} and later in single spin states of sodium 23 ($^{23}$Na) \cite{2} and lithium 7
($^{7}$Li) \cite{3}. In these systems their spin degrees of freedom were frozen. BEC of atoms in a single spin state is referred
to as a scalar BEC.

The Hamiltonian of the system (with frozen spin degrees of freedom) in terms of the field operator $\hat{\Psi}(\mathbf{r},t)$ is
\begin{align}
H= \frac{\hbar ^2}{2 m } \int \nabla \hat{\Psi} ^{\dagger}(\mathbf{r},t) \nabla \hat{\Psi}(\mathbf{r},t) d   \mathbf{r}
+\frac{1}{2} \int \hat{\Psi} ^{\dagger}(\mathbf{r},t) \hat{\Psi} ^{\dagger}(\mathbf{r}',t) V( \mathbf{r}'-\mathbf{r} ) \hat{\Psi}(\mathbf{r},t) \hat{\Psi}(\mathbf{r}',t) d \mathbf{r} d \mathbf{r}',
\end{align}
where $m$ is the mass of the particles and $V(\mathbf{r})$ is the potential of their interaction. In the rarefied gas only the two-particle interactions are taken into account \footnote{For some (widely accepted) notations in this sub-section are used letters, which could bear a different meaning in the following sections. Hopefully this should be obvious from the context and will not lead to confusion.  }. The field operator satisfies the cannonical commutation relations
\begin{align}
[\hat{\Psi}(\mathbf{r},t), \hat{\Psi} ^{\dagger}(\mathbf{r}',t)]&=\delta( \mathbf{r}-\mathbf{r}' ) \\
[\hat{\Psi}(\mathbf{r},t), \hat{\Psi} (\mathbf{r}',t)]&=0.
\end{align}

For an uniform gas with cyclic boundary conditions (when the momentum takes discrete values) we can expand the field operator as
\begin{equation}\label{eq:01}
\hat{\Psi}(\mathbf{r},t)=\frac{1}{\sqrt{V}}\sum_{\mathbf{p}} \hat{a}_{\mathbf{p}}e^{\frac{i \mathbf{p\cdot r}}{\hbar}},
\end{equation}
where $ \hat{a}_{\mathbf{p}}(t)$ is annihilation operator, annihilating a particle with momentum $\mathbf{p}.$ The Hamiltonian becomes
\begin{align}
H= \frac{1}{2 m } \sum_{\mathbf{p}} \mathbf{p}^2 \hat{a}_{\mathbf{p}}^{\dagger} \hat{a}_{\mathbf{p}}
+\frac{1}{2V} \sum_{\mathbf{p_1,p_2,q}} V_{\mathbf{q}} \hat{a}_{\mathbf{p_1+q}}^{\dagger}\hat{a}_{\mathbf{p_2-q}}^{\dagger} \hat{a}_{\mathbf{p_1}}
\hat{a}_{\mathbf{p_2}},
\end{align}
where
\begin{equation}\label{eq:02}
  V_{\mathbf{q}}=\int V(\mathbf{r}) e^{-\frac{i \mathbf{q\cdot r}}{\hbar}} d \mathbf{r}.
\end{equation}
In the case where the external field is zero, the equation for $\hat{\Psi}(\mathbf{r},t)$ is
\begin{equation}\label{eq:03}
  i\hbar \frac{\partial \hat{\Psi}(\mathbf{r},t)}{\partial t} = [\hat{\Psi}(\mathbf{r},t),H]=\left( -\frac{\hbar^2 \nabla ^2}{2m } + \int
    \hat{\Psi} ^{\dagger}(\mathbf{r}',t) V ( \mathbf{r}'-\mathbf{r}) \hat{\Psi}(\mathbf{r}',t) d \mathbf{r} ' \right) \hat{\Psi}(\mathbf{r},t),
\end{equation}
One can make a further approximation by replacing $\hat{\Psi}(\mathbf{r},t)$ with some classical function, ${\Phi}(\mathbf{r},t),$ also known as the
wave function of the condensate \cite{PS}, when the potential  $V ( \mathbf{r})$ is replaced by some effective potential $V _{\text{eff}}( \mathbf{r} ),$
which corresponds to the born approximation and then the coupling constant $g=\int V _{\text{eff}}( \mathbf{r} ) d \mathbf{r}$ could be introduced. It could be shown that
\begin{equation}\label{eq:05}
  g=\frac{4 \pi \hbar ^2 a}{m}
\end{equation}
and, strictly speaking could have both positive and negative values, however, for simplicity let us assume that $g>0.$
The equation for the wave function of the condensate becomes
\begin{equation}\label{eq:06}
  i\hbar \frac{\partial {\Phi}(\mathbf{r},t)}{\partial t} +\left( \frac{\hbar^2 \nabla ^2}{2m } - g |\Phi(\mathbf{r},t)|^2 \right) {\Phi}(\mathbf{r},t)=0,
\end{equation} known also as the (scalar) Gross-Pitaevskii  equation, \cite{Gr,Pit,PS}. Moreover, the normalization of the wave function is related to the total number of particles,
\begin{equation}\label{eq:07}
  N= \int |{\Phi}(\mathbf{r},t)|^2 d \mathbf{r}
\end{equation} and therefore the particle density of the (inhomogeneous) gas is given by
\begin{equation}\label{eq:08}
  n(\mathbf{r},t)=|{\Phi}(\mathbf{r},t)|^2 .
\end{equation}
The presence of a large number of atoms in a single state is called a Bose-Einstein condensate (BEC).
It can be described by the wave function, which satisfies the Gross-Pitaevskii equation.
In one dimension this is the well-known integrable scalar Nonlinear Schr\"odinger Equation (NLS), see for example the monograph \cite{AbwSeg, FaTa, Mono}.

Let us now separate the (fast) oscillations of ${\Phi}(\mathbf{r},t)$ by writing
\begin{equation}\label{eq:09}
  {\Phi}(\mathbf{r},t)=\psi(\mathbf{r},t)e^{-i (\mu/\hbar) t}
\end{equation} where $\mu$ is the chemical potential. Then the equation for $\psi$ becomes
\begin{equation}\label{eq:10}
  i\hbar \frac{\partial \psi(\mathbf{r},t)}{\partial t} + \frac{\hbar^2}{2m } \nabla ^2\psi +g(\rho^2 - |\psi(\mathbf{r},t)|^2) \psi(\mathbf{r},t)=0,
\end{equation} where $\rho^2= \mu/g$ is a positive constant and,  due to \eqref{eq:08} and \eqref{eq:09},  $n(\mathbf{r},t)=|\psi(\mathbf{r},t)|^2 $ is the inhomogeneous particle density of the gas. The boundary conditions in such case are $n= |\psi(\mathbf{r},t)|^2 \rightarrow \rho^2$ when $|\mathbf{r}| \rightarrow \infty ,$ that is, the gas density, far from the inhomogeneous region, approaches some average constant value given by $\rho^2.$

Let us now consider the soliton solution of \eqref{eq:10} in the one-dimensional case. This is an integrable MNLS equation with constant boundary conditions, for the inverse scattering theory see for example \cite{FaTa}. One can verify that there is a solution in the form of a "gray"
soliton in the form
\begin{equation}\label{eq:11}
  \psi(x,t)= \rho e^{i\theta}(\cos \alpha + i \sin \alpha \tanh \xi(x,t)), \quad \xi = B(x-x_0 -vt)
\end{equation}
where the constant parameters are $\theta, \alpha$ and $x_0,$ while
\begin{equation}\label{eq:12}
  B=\pm \frac{\sqrt{g_1m} \rho \sin \alpha }{\hbar}, \, \, v= \mp \rho \sqrt{\frac{g_1}{m}}\cos \alpha,
\end{equation} where $g_1$ is the one-dimensional coupling constant.

One can check that for this solution $\psi(\pm \infty,t)=\rho \exp(i(\theta \pm \alpha))$ and also the gas density is
\begin{equation}\label{eq:12'}
  n= |\psi(x,t)|^2=\rho^2\left( 1- \frac{\sin^2 \alpha}{\cosh^2 \xi}\right ).
\end{equation}
For $\alpha = \pm \pi/2$ there is a spot with a zero density ("dark" soliton), however the velocity in this case is $v=0$ and, thus, it is also called "stationary kink", see more details in \cite{Fra}. The other cases, for this reason, are known as "gray" solitons.

\subsection{Spinor Bose-Einstein condensates, the Gross-Pitaevskii equation}
In the spinor BEC each bosonic atom has the hyperfine spin of integer $F.$ The condensate in this case is described by $(2F + 1)$ - component
macroscopic wave function, related to the internal $(2F + 1)$ spin degrees of freedom \cite{spinBEC,Fra}. A spinor BEC was first realized in a gas
of spin-1 $^{23}$Na atoms confined in an optical dipole trap in 1998 \cite{4}, opening up a new research arena of ultracold atomic systems.
Recently, a BEC of Europium atoms has been observed \cite{EU}, for which $F=1-6$ for $^{151}$Eu and $^{153}$Eu.

The time evolution of the spinor BEC is described by a $(2F + 1)$-component Gross-Pitaevskii equation. In the $F=1$ case in the lack of
external field the Gross-Pitaevskii equation for the vector-valued wave function $\Phi=(\Phi_{-1},\Phi_0, \Phi_1),$ in one space dimension has the form \cite{sys,Wad04}
\begin{equation}\label{f1bec}
  \begin{split}
i\hbar \frac{\partial \Phi_{-1}}{ \partial t }  &+ \frac{\hbar^2}{2m}\partial_x^2 \Phi_{-1}+(g_0+g_2)(|\Phi_{-1}|^2+|\Phi_0|^2+|\Phi_1|^2)\Phi_{-1} +g_2(\Phi_0^2-2 \Phi_{-1}\Phi_{1} ){\Phi}_{1}^* =0,\\
i\hbar \frac{\partial \Phi_{0}}{ \partial t } &+    \frac{\hbar^2}{2m}\partial_x^2 \Phi_{0}+(g_0+g_2)(|\Phi_{-1}|^2+|\Phi_0|^2+|\Phi_1|^2)\Phi_{0} -g_2(\Phi_0^2-2 \Phi_{-1}\Phi_{1} ){\Phi}_{0}^* =0,  \\
i\hbar \frac{\partial \Phi_{1}}{ \partial t } &+ \frac{\hbar^2}{2m}\partial_x^2 \Phi_{1}+(g_0+g_2)(|\Phi_{-1}|^2+|\Phi_0|^2+|\Phi_1|^2)\Phi_{1} +g_2(\Phi_0^2-2 \Phi_{-1}\Phi_{1} ){\Phi}_{-1}^* =0,
 \end{split}
 \end{equation}
where $g_0, g_2$ are coupling constants, which depend on the physical parameters of the system. The wave functions are normalized to the number of atoms of each fraction $$\int |\Phi_j|^2 dx =N_j,$$ where $j= \pm 1,0,$
and $\sum N_j=N $ is the total number of atoms in the condensate.
The system \eqref{f1bec} is a multi-component MNLS system. Therefore, the appearance of coherent structures in the form of multi-component solitons is expected in such systems. To analyze such nonlinear evolution equations exactly, we concentrate on the one dimensional $F = 1$ spinor condensate.

The integrability of the system \eqref{f1bec} depends on the ratio of the coefficients in front of the nonlinear terms, that is on the ratio
\begin{equation}\label{ratio}
  \delta=\frac{g_2}{g_0} = \frac{a_2-a_0}{a_0+2a_2}
\end{equation}
where $a_F$ is the $s$-wave scattering length for the channel of a total hyperfine spin $F.$  The parameter $a_F$ characterizes the interaction strength between two colliding atoms in the low-energy (s-wave) scattering regime, where $F $ is the total hyperfine spin of the colliding pair. In the case of spin 1 particles, $F=0$ or $F= 2. $ The $F = 2$ case corresponds to the parallel spin collision and the $F = 0$ case - to the antiparallel spin collision \cite{Kiv,Fra,Wad06}. In the situation $|\delta | \ll 1$ the system \eqref{f1bec} can be approximated by the vector MNLS equation that generalizes the Manakov model \cite{Man, KEGKS-04} for three and more components, and \cite{ForKu, VG-05, VG-09, Ger1}.
\begin{equation}\label{f1becVectNLS}
  \begin{split}
i\hbar \frac{\partial \Phi_{-1}}{ \partial t }   &+ \frac{\hbar^2}{2m}\partial_x^2 \Phi_{-1}+g_0(|\Phi_{-1}|^2+|\Phi_0|^2+|\Phi_1|^2)\Phi_{-1} =0,\\
i\hbar\frac{\partial \Phi_{0}}{ \partial t }   &+    \frac{\hbar^2}{2m}\partial_x^2 \Phi_{0}+g_0(|\Phi_{-1}|^2+|\Phi_0|^2+|\Phi_1|^2)\Phi_{0}=0, \\
i\hbar \frac{\partial \Phi_{1}}{ \partial t }   &+ \frac{\hbar^2}{2m}\partial_x^2 \Phi_{1}+g_0 (|\Phi_{-1}|^2+|\Phi_0|^2+|\Phi_1|^2)\Phi_{1} =0.
 \end{split}
 \end{equation}
  For the case of constant boundary conditions, see \cite{LOMI, Wad, spinBEC, Ger3,  BiFPrin*16, prinari2, Wad06, prinari, LOMI} and the references therein.

Another integrable case is the situation with couplings $g_0 =g_2 < 0,$ when $\delta=1,$  studied in \cite{Wad, Wad04}. This situation corresponds to
attractive mean-field interaction and ferromagnetic spin-exchange interaction. However, there is another configuration with $\delta=1,$ when $g_0 =g_2 > 0, $ it was studied in \cite{Wad06}. This corresponds to the situation with repulsive inter-atomic interaction and anti-ferromagnetic spin-exchange interaction.

The system  \eqref{f1bec} with $\delta=1$ ($ g_0 =g_2$) can be written as an integrable multicomponent NLS on symmetric spaces in two equivalent forms: by using the
symmetric spaces SO(5)/(SO(3) $\times$ SO(2)) of type BD.I and SP(4)/SU(2) of type C.I.  The two symmetric spaces are equivalent, that is,  SP(4)/SU(2) is equivalent to SO(5)/(SO(3) $\times$ SO(2)) and they both are parameterized by a 3-component vector.

The formulation on the BD.I type symmetric space is also known as the Kulish-Sklyanin model \cite{KS} and has been studied further in \cite{Ger1,Ger2}.

Alternatively, one can study the integrable system \eqref{f1bec} with $\delta=1$ on the SP(4)/SU(2) symmetric space, which has some advantages when constant boundary conditions are imposed in relation to the study of solitary waves of the particle density. Dark solitons of the integrable model with $\delta=1$ have been obtained in \cite{Wad06}.

At the end of this subsection we also mention another trend, which does not use the inverse scattering method, and which is devised for deriving exact periodic solutions of the MNLS equations. Using this approach, one could demonstrate that for special sets of initial conditions the solution undergo modulational instabilities, see \cite{KEGKS-04, VG-NA-09a, 73, 95, VG-VA-06, GKV-09} and the references therein.

\subsection{Generalized Fourier transforms}

The interpretation of the inverse scattering method  as a generalized Fourier transform  dates back to the seminal paper by
Ablowitz, Kaup, Newell and Segur \cite{AKNS}. In it, it was demonstrated that the mapping between the potential of the Lax operator $L$
and the scattering data $\mathcal{T}$ uses the `squared solutions` of $L$. Therefore, a rigorous proof of this interpretation required to test whether the ``squared solutions" satisfy the completeness relation. This fact was noticed by Kaup who guessed the form of the completeness relation  \cite{DJK1}. Soon after that Kaup's completeness relation was proved rigorously  in \cite{GKh1, GKh2}.
Of course, the aforementioned  papers used the simplest non-trivial Lax operator, now known as the Zakharov-Shabat system.
It is  quite natural that this idea  can be generalized to Zakharov-Shabat operators related to simple Lie algebras $\mathfrak{g}$:
\begin{equation}\label{eq:L}\begin{split}
 L \psi \equiv i \frac{\partial \psi}{ \partial x} + U(x,t,\lambda) \psi(x, t,\lambda)=0, \qquad U(x, t,\lambda) =Q(x, t) - \lambda J
\end{split}\end{equation}
where $J $ is a constant diagonal matrix and $Q(x,t)$ is an off-diagonal matrix. This choice of the Lax operator is obtained by the classical gauge fixing \cite{ZMNP}. For the algebra $sl(2)$ the matrix $J \simeq \sigma_3$. The corresponding inverse spectral problem  has been solved earlier by Gelfand--Levitan--Marchenko. This was a solid ground for solving the Korteweg-de Vries and the scalar NLS equations.

Solving the inverse spectral problem for the more general Zakharov-Shabat system, e.g. for $L$ related to the $sl(n)$ algebra, was not that straightforward. The corresponding inverse spectral problem was based on the concept of the fundamental analytic solution (FAS), which was constructed by A. B. Shabat \cite{Sh, Sha}. The FAS are related to the Jost solutions, but unlike the Jost solutions, they are analytically extendable, for example,  to the upper or lower half-complex planes of the spectral parameter $\lambda$. They are used in the reformulation of the inverse scattering problem as a Riemann-Hilbert problem. Solving the  Riemann-Hilbert problem then allows for the recovery of the potential $Q(x,t)$ that describes the soliton solutions of the original nonlinear evolution equation.

If $J = \diag (a_1, a_2, \dots, a_n) $  has real components $a_j$ one can construct two FAS $\chi^+ (x,t,\lambda)$ and $\chi^- (x,t,\lambda)$ which are analytic in the upper complex $\lambda$-plane $\mathbb{C}_+$ and in the lower complex $\lambda$-plane $\mathbb{C}_-$ respectively. We point out that the upper indices $\pm$ here are related to the analitycity properties and not to the CBC at $x\to \pm \infty.$  The FAS are related to the Jost solutions as follows:
\begin{equation}\label{eq:Jo}\begin{split}
 \chi^\pm (x,t,\lambda) =\phi (x,t,\lambda) S^\pm(\lambda), \qquad  \chi^\pm (x,t,\lambda) =\psi (x,t,\lambda) T^\mp(\lambda) D^\pm(\lambda),
\end{split}\end{equation}
where the $x$-independent  matrices are the factors in the Gauss decomposition of the scattering matrix $T(t,\lambda):$
\begin{equation}\label{eq:GausT}\begin{split}
 T(t,\lambda) = T^-(t,\lambda) D^+ (\lambda) \hat{S}^+(t,\lambda)=  T^+(t,\lambda) D^- (\lambda) \hat{S}^-(t,\lambda).
\end{split}\end{equation}
Here $S^+ (t,\lambda)$ and  $T^+ (t,\lambda)$  (resp. $S^- (t,\lambda)$ and  $T^- (t,\lambda)$) are upper triangular (resp. lower triangular) matrices with unit entries on the diagonals; $D^\pm (\lambda)$ are diagonal matrices, analytical in $\mathbb{C}_\pm$. We note that the upper indices $\pm$ of the factors $S,T$ and $D$ in the Gauss decomposition are not related to the CBC at $x\to \pm \infty.$ For the simplification of notations, we use the ``hat" here to denote the corresponding inverse matrix.
 Knowing the FAS one can check that they satisfy canonically normalized Riemann-Hilbert problem:
 \begin{equation}\label{eq:Rhp}\begin{split}
  \chi^+ (x,t,\lambda) = \chi^- (x,t,\lambda) G(t,\lambda), \qquad G(x,t,\lambda) = \hat{S}^- S^+(t,\lambda) \quad \text{for } \,\lambda \in \mathbb{R}.
 \end{split}\end{equation}
This important fact was at the core of the Zakharov-Shabat dressing method; see \cite{ZaSha1, ZaSha2, ContM}; see also \cite{VG-GG-12} and the references therein.

The corresponding squared solutions for such Lax operators were constructed using the FAS and the Cartan-Weyl basis of the corresponding algebra:
\begin{equation}\label{eq:ealf}\begin{split}
 e_\alpha^\pm (x,t,\lambda) = \pi_J (\chi^\pm E_\alpha \hat{\chi}^\pm(x,t,\lambda)),
\end{split}\end{equation}
where $\pi_J = \ad_J^{-1} \ad_J$ is the projector onto the image of the operator $\ad_J$, which acts on any element $X$ of the algebra by $\ad_J X = [J, X]$.
Thus it is obvious that the squared solutions: (a) are elements of the algebra, and (b) are analytic functions of $\lambda$.
Their completeness relations are derived by applying the contour integration method on conveniently chosen Green function, see \cite{IP2, ContM}.

The next difficulty came up with the Lax operators (\ref{eq:L}) whose $J$ have complex eigenvalues. The problem for constructing the FAS in these cases was resolved by Beals and Coifman \cite{BeCo1, BeCo2} who analyzed $L$ related to the algebra $sl(n)$. The substantial difference with the previous cases was, that the complex plane had to split into several sectors (determined by the complex eigenvalues $a_k$) and in each of the
sectors a unique FAS can be defined. Beals and Sattinger \cite{BeSat} were able to derive the action-angle variables of their rather complicated systems. Beals and Coifman results were generalized to $L$ related to any simple Lie algebra $\mathfrak{g}$ \cite{GeYa}.
An important subclass of Lax operators $L,$ whose $J$-matrices are complex valued are the ones which are subject to Mikhailov reductions \cite{Mikh}.
More specifically we mean Lax operators subject to Coxeter $\mathbb{Z}_h$ reductions, where $h$ is the Coxeter number of $\mathfrak{g}$, see \cite{GeYasiam}.
Then we get a set of $2h$ rays starting from the origin of the complex plane, that close equal angles $\pi/h$. In each of the sectors $\Omega_\nu$ which is between the neighboring rays $l_\nu, l_{\nu+1}$, $\nu = 0, 1, \dots 2h-1$ one can define FAS and the Coxeter transformations maps the FAS of
$\Omega_\nu $ to the FAS of $\Omega_{\nu +2} $.

The multi-component NLS equations obtained with the above construction originate from Lax representation, with Lax operators associated with a specific symmetric space, \cite{ForKu, Basic}.

 This method was applied to a wide class of Lax operators. It was most natural to study the class of Lax operators, linear in $\lambda$ and related to the simple Lie algebras or to the symmetric (or homogeneous) spaces associated to a simple Lie algebra, see \cite{GeKu2, IP2, ContM, Basic}.
 In fact, the expansions over the squared solutions are spectral decompositions of the so-called recursion operators $\Lambda$, for which the squared solutions are eigenfunctions:
 \begin{equation}\label{eq:Lame}\begin{split}
  \Lambda  e_\alpha^\pm (x,t,\lambda) = \lambda e_\alpha^\pm (x,t,\lambda).
 \end{split}\end{equation}
 Though the recursion operators are integro-differential operators, acting on the potential $Q(x,t)$ they produce hierarchies of local NLEE, such as:
 \begin{equation}\label{eq:LamN}\begin{split}
  i \ad_J^{-1} \frac{\partial Q}{ \partial t} + \Lambda^N Q(x,t) =0.
 \end{split}\end{equation}
For the simplest case of $sl(2)$, using the expansions of $\ad_J^{-1}\frac{\partial Q}{ \partial t }$ and of $Q(x,t)$ over the squared solutions we have
(see \cite[chapter 5]{Mono}):
\begin{equation}\label{eq:expans}\begin{split}
i \sigma_3 \frac{\partial Q}{ \partial t} & = \frac{i}{\pi} \int_{-\infty}^{\infty} d\lambda\; \left( \frac{\partial \tau^+}{ \partial t} e^+(x,t,\lambda) + \frac{\partial \tau^-}{ \partial t} e^-(x,t,\lambda) \right), \\
  \Lambda^N Q(x,t) &= \frac{1}{\pi} \int_{-\infty}^{\infty} d\lambda\; \lambda^N \left( \tau^+(t,\lambda) e^+(x,t,\lambda) - \tau^-(t,\lambda) e^-(x,t,\lambda) \right),
\end{split}\end{equation}
one easily proves that the NLEE (\ref{eq:LamN}) becomes equivalent to a set of linear evolution equation for the scattering data:
\begin{equation}\label{eq:linev}\begin{split}
 i \frac{\partial \tau^\pm}{ \partial t } \pm \lambda^N \tau^\pm (t,\lambda)=0.
\end{split}\end{equation}

 These NLEE  have also hierarchies of compatible Hamiltonian structures.  The relevant
hierarchies of  NLEE obtained this way are the MNLS (symmetric spaces) or $N$-wave types equations (homogeneous spaces).
Kaup and Newell also demonstrated that the completeness of squared solutions can be used as a fundamental in the investigation of the associated hierarchy of NLEE \cite{KN79}.

 A Lax operator in the form of a polynomial pencil in $\lambda$ was first used by Kaup and Newell \cite{KaNew} who applied this method for a quadratic pencil to derive and integrate the so-called derivative MNLS. For this $2\times 2$ quadratic pencil $\tilde{L}= \lambda Q(x,t) -\lambda^2 J,$ and the completeness of the squared solutions was proven in \cite{GIK-tmf44}.

Another important class of integrable systems is related to the well known discrete Ablowitz-Ladik system \cite{AblLad}.
The completeness relation for its squared solution and the hierarchy of the differential-difference NLE were proven in \cite{GIK-JMP25}.

Commenting on the relation between mathematical results and physical applications, we mention that the Manakov system \cite{Man} has an important application to fiber optics because it describes the birefringence of the optical pulses. The importance of the ``squared solutions" for the data interpretation has been shown in \cite{Vnls17, Vnls17a, Vnls18, NFT1}.
In practical applications using the direct nonlinear Fourier transform one could determine the continuous and discrete spectrum of the signal; see e.g. \cite{NFT2, NFT3}. The reconstruction of the signal from its spectrum is performed using the inverse nonlinear Fourier transform. An important role for the recovery of the signal also plays the spectral curve.

There is a class of NLEE to which these ideas have not been developed so extensively. An important example of these NLEE are the MNLS with constant boundary conditions (CBC). In fact, Konotop and Vekslerchik \cite{KonVek} derived the completeness relation for the scalar NLS equation with CBC. They were able to use it for analyzing the stability of the dark solitons.

However, so far the CBC completeness relations have not been used for the formulation and for the description of the soliton hierarchy.
There is a fundamental difficulty for this. Requiring that the potential $Q(x,t)$ of the MNLS has constant limits $Q_{\pm}$ when $x\to \pm \infty$ means that the matrix valued function $Q(x,t)$ {\bf does not} belong to any linear functional space. Indeed, if there is such a space of functions with fixed asymptotic values at $\pm \infty$, then $2Q(x,t)$ approaches the limit $2Q_\pm$ for $x\to \pm \infty$ and therefore it does not belong to the same functional space. In the monograph \cite{FaTa} one can find detailed description of the phase space of NLS with CBC.  In fact this equation possesses topological integrals of motion which are provided by the differences of the asymptotic phases of the potential.
In conclusion, one can derive completeness of the squared solutions, but it is {\bf not} possible to expand $Q(x,t)$ over them. Thus, one of our main aims in this study is to demonstrate how this difficulty can be overcome.

 In Section 2 we outline the structure of the Lax representation both for vanishing and constant boundary conditions. We also introduce the Jost solutions,
and outline the construction of the FAS. At the end we derive the time-dependence of the scattering matrix and formulate two minimal sets of scattering data.  In Section 3 we derive the Wronskian relations
which allows us to define the ``squared solutions" and the mappings between $\ad_J^{-1} Q_x$ and the scattering data, as well as the mapping between
$\ad_J^{-1} \delta Q$ and the variations of the scattering data. Section 4 contains the description of the MNLS hierarchy for CBC. The Green function for the `squared solutions` is introduced in Section 5. Applying to it the contour integration method we derive the completeness relations for the `squared solutions` for CBC. Section 6
starts with the expansions of $\ad_J^{-1} Q_x$ and $\ad_J^{-1}\delta Q$ over the squared solutions. Using them we prove a theorem about the equivalence of the equations
from MNLS hierarchy  and the time dependence of the scattering data. The last Section 8 contains discussion and some open problems.

\section{The Lax representation, Jost solutions and FAS }

In this Section we start with two typical constructions of the Lax pair.
On the Lax pairs for the MNLS with CBC typically anti-hermitian involutions  $Q(x,t) = - Q^\dag(x,t)$ are imposed.

\subsection{Symmetric space  of $sp(4)$ and spin-1 BEC; VBC}

The symmetric space of C.I type is based on the corresponding Cartan involution. It is determined by the choice of $J \in \mathfrak{h}$, an element from the Cartan subalgebra of $\mathfrak{g}.$ The choice of $J$ which we use is
\begin{equation}\label{eq:J}\begin{split}
 J =\frac{1}{2} \left(\begin{array}{cc} \openone_2 & 0 \\ 0 & -\openone_2   \end{array}\right)
\end{split}\end{equation}
and is dual to the vector $\vec{a} = \frac{1}{2}(e_1 + e_2)$ where $\{e_1,e_2\}$ is the standard Cartesian basis in two dimensions. The system of positive roots $\Delta_+$ of $sp(4)$ can be split as follows:
\begin{equation}\label{eq:c20}\begin{split}
& \Delta_+ = \Delta_{0,+} \cup \Delta_{1,+} , \qquad  \Delta_{0,+} \equiv \{ e_1 - e_1\}, \qquad
 \Delta_{1,+} \equiv \{ e_i + e_j \} \cup \{ 2e_1, 2e_2 \},\\
&\mbox{if} \quad  \alpha \in \Delta_{0,+}  \quad \mbox{then} \quad \alpha (J)\equiv \alpha \cdot \vec{a} =0; \qquad
\mbox{if} \quad  \beta \in \Delta_{1,+}  \quad \mbox{then} \quad \beta(J)\equiv \beta \cdot \vec{a} =1.
\end{split}\end{equation}
This allows a $\mathbb{Z}_2$-grading in $\mathfrak{g}\simeq sp(4)$; i.e. we can split the algebra
into two parts $\mathfrak{g} \equiv \mathfrak{g}^{(0)} \cup  \mathfrak{g}^{(1)},$ which have the following properties.
If we introduce
\begin{equation}\label{eq:c21}\begin{split}
& X_1, X_2 \in \mathfrak{g}^{(0)} \quad \mbox{i.e.} \quad X_k =\sum_{\alpha\in\Delta_0^+ }^{} (x^+_{k,\alpha} E_\alpha +x^-_{k,\alpha} E_{-\alpha}) + \sum_{j=1}^{r} y_{k,j} H_j, \\
& Y_1, Y_2 \in \mathfrak{g}^{(1)} \quad \mbox{i.e.} \quad Y_k = \sum_{\alpha \in\Delta_1^+ }^{} (y^+_{k,\beta} E_\beta +y^-_{k,\beta} E_{-\beta}) ,
\end{split}\end{equation}
where  $E_{\pm \alpha}$,  $E_{\pm \beta}$ and $H_j$ are the Cartan-Weyl basis of $\mathfrak{g}$, then
\begin{equation}\label{eq:gradg}\begin{split}
  [X_1, X_2] \in \mathfrak{g}^{(0)}, \qquad [X_1, Y_2] \in \mathfrak{g}^{(1)}, \qquad [Y_1, Y_2] \in \mathfrak{g}^{(0)}.
\end{split}\end{equation}
In particular, $\mathfrak{g}^{(0)}$ is the kernel of $\ad_{J}$, i.e. $[J, X_k] =0$, while $\mathfrak{g}^{(1)}$ is the image of $J$,
i.e. the elements $Y \in \mathfrak{g}^{(1)}$ do not commute with $J$.

The standard Lax pair for MNLS related to C.I type symmetric space has the form:
\begin{equation}\label{eq:8.1}\begin{split}
L\psi & \simeq \left( i \frac{\partial }{ \partial x } +Q(x,t) - \lambda J \right)\psi(x,t,\lambda) =0,
\qquad Q(x,t)= \sum_{\alpha \in\Delta_1^+ }^{} (q^+_{k,\beta} E_\beta +q^-_{k,\beta} E_{-\beta}) \in \mathfrak{g}^{(1)}, \\
M\psi & \simeq \left( i \frac{\partial }{ \partial t } +V_{1,0}(x,t) + \lambda (Q(x,t) - \lambda J )\right)\psi(x,t,\lambda) =
\psi(x,t,\lambda) C(\lambda),
\end{split}\end{equation}
where $J$ is given by (\ref{eq:J}) and $C(\lambda) = -\lambda^2 J$. The quantities $E_{\pm \beta}$ are the Weyl generators.

 This is one of the important and best known cases, see \cite{Wad, Wad04, Wad06}. We mention this case not only for completeness. In the second part of the paper we will derive the GFT for spin-1 BEC and  will describe the Hamiltonian hierarchy to which it belongs.

Indeed, it is well known that integrable MNLS equations \cite{ForKu} arise from Lax representations, related to Hermitian symmetric spaces \cite{Helg}.
Since spin-1 BEC is a 3-component MNLS, we need to describe the corresponding C.I symmetric spaces.
So we start with the structure of the class of C.I symmetric space in Cartan's classification.
In what follows, we also need $\ad_J^{-1}$ as well as the projector $\pi_J = \ad_J^{-1} \ad_J$. Both can be
easily evaluated using the fact that $\ad_J^2 Q=  Q$, which means that $\ad_J^{-1} \equiv  \ad_J$.

The Weyl generators $E_{\pm \beta}$ are given in the Appendix.  Thus we have:
\begin{equation}\label{eq:sp4}\begin{split}
 U(x,t,\lambda) &=   Q(x,t) - \lambda J  = \left(\begin{array}{cc} -\frac{ \lambda}{2}\openone & \q \\ \varepsilon \q^\dag & \frac{\lambda}{2} \openone \end{array}\right),
 \qquad \q = \left(\begin{array}{cc} \frac{iq_2}{\sqrt{2}} & q_3 \\ q_1 & -\frac{iq_2}{\sqrt{2}}   \end{array}\right),
 \quad \varepsilon=\pm 1.
 %
\end{split}\end{equation}

The compatibility condition $[L, M]=0$  must hold identically with respect to $\lambda$. The term proportional to $\lambda$ gives:
\begin{equation}\label{eq:Vf}\begin{split}
  V_0^{\rm f} = i \ad_J^{-1} \frac{\partial Q}{ \partial x } = i \left[ J, \frac{\partial Q}{ \partial x }\right].
\end{split}\end{equation}
where $V_0^{\rm f}$ is the block-off-diagonal part of $V_0$. The choice of $J$ in \eqref{eq:J} leads to the identity $\ad_J^{-1}=\ad_J.$
The block-diagonal term of the $\lambda$-independent term allows us to determine the block-diagonal  part of $V_0$:
\begin{equation}\label{eq:Vd}\begin{split}
& \frac{\partial V_0^{\rm d}}{ \partial x } = -  \left[ Q, [J, Q_x]\right] =   \frac{\partial }{ \partial x } (2JQ^2), \\
& \qquad \mbox{i.e.} \qquad V_0^{\rm d} = 2JQ^2,
\end{split}\end{equation}

The $\lambda$-independent term in the compatibility condition leads to the MNLS, that is:
\begin{equation}\label{eq:nle0}\begin{split}
 i \frac{\partial Q}{ \partial t} & - i \frac{\partial V_0^f}{ \partial x } - [ Q(x,t), V_0^{\rm d} ]=0,\\
  i \frac{\partial Q}{ \partial t} & +[J, Q_{xx}] -2 [  Q(x,t), J Q^2 ]=0.
\end{split}\end{equation}

Written in components, the equation (\ref{eq:nle0}) is
\begin{equation}\label{eq:sp4BEC}\begin{split}
i \frac{\partial q_1}{ \partial t } + \frac{\partial^2 q_1 }{ \partial x^2 } + \varepsilon \Big(2(|q_1|^2 +|q_2|^2+ |q_3|^2) q_1(x,t) + ( q_2^2 -2q_1q_3)  q_3^*(x,t)\Big) =0, \\
i \frac{\partial q_2}{ \partial t } +\frac{\partial^2 q_2 }{ \partial x^2 }+\varepsilon \Big(2(|q_1|^2+|q_2|^2 + |q_3|^2) q_2(x,t) -(q_2^2 -2 q_1  q_3) q_2^*(x,t)\Big) =0, \\
i \frac{\partial q_3}{ \partial t } + \frac{\partial^2 q_3 }{ \partial x^2 } +\varepsilon \Big (2(|q_1|^2+|q_2|^2 + |q_3|^2) q_3(x,t)  +(q_2^2 -2q_1 q_3) q_1^*(x,t) \Big ) =0,
\end{split}\end{equation}
This equation reproduces \eqref{f1bec} in the special case $g_0=g_2$ (up to rescaling of the variables), the set of variables $(q_1,q_2,q_3)$ corresponds to the set $(\Phi_{-1},\Phi_0,\Phi_1).$  The equation \eqref{eq:sp4BEC} is studied also in \cite{NikAtaMe}.

\subsection{Symmetric space of $sp(4)$ and spin-1 BEC:  CBC}

The Lax operator for the MNLS with CBC for the $sp(4)$ algebra differs from $L$ in (\ref{eq:8.1}) in two ways. The first one is that $Q(x,t)$
is subject  to an anti-hermitian involution:
\begin{equation}\label{eq:Qinv}\begin{split}
 Q(x,t) = - Q(x,t)^\dag, \qquad \mbox{i.e.} \qquad Q(x,t) = \left(\begin{array}{cc} 0 & \q \\ -\q^\dag  & 0 \end{array}\right),
\end{split}\end{equation}
so from now on $\varepsilon =-1$. The second one is that the potential tends to constants for $x\to \pm \infty$, i.e. $\lim_{x\to \pm \infty} Q(x,t) = Q_\pm$. Thus we get the asymptotic operators:
\begin{equation}\label{eq:Lpm}\begin{split}
 L_\pm = i \frac{\partial }{ \partial x } + U_\pm(\lambda), \qquad U_\pm = Q_\pm - \lambda J,
\end{split}\end{equation}
which must possess two important properties that guarantee the integrability of the corresponding MNLS, namely $L_+$ and $L_-$ must have the same spectra,
and they must be compatible with the structure of the symmetric space. This means that after diagonalization $U_\pm$ must be proportional to $J$.  This
conditions are satisfied if we assume, following \cite{Wad06} that $Q_+^2 = Q_-^2 =\const \openone$; this is equivalent to
\begin{equation}\label{eq:qpm}\begin{split}
 \q_\pm \q^\dag_\pm = \q^\dag_\pm \q_\pm = \frac{1}{2}\rho^2 \openone_2.
\end{split}\end{equation}

Calculating the compatibility conditions of the Lax pair in a way, similar to the one in Subsection 2.1,
and taking into account the CBC in the evaluation of $V_0^{\rm d}$ as in \eqref{eq:Vd} we obtain the corresponding spin-1 BEC
equation in the form
\begin{align}\label{MNLS_CBC}
  iQ_t + [J,Q_{xx}]-2[Q,J(Q^2-Q_{\pm}^2 )]=0.
\end{align}
The equation in terms of $\bf{q}$ is
\begin{equation}\label{11}
  i\mathbf{q}_t +  \mathbf{q}_{xx} - ( 2 \mathbf{q}\mathbf{q}^{\dagger}\mathbf{q} -\mathbf{q}
  \mathbf{q} _{\pm}  ^{\dagger}\mathbf{q}_{\pm} - \mathbf{q}_{\pm}\mathbf{q}_{\pm}^{\dagger}\mathbf{q}    )=0
\end{equation}
where $ \mathbf{q} _{\pm}  =  \lim_{x \to \pm \infty} \mathbf{q}(x,t) .$

In components the above equations are:
\begin{equation}\label{eq:sp4BEC_2}\begin{split}
i \frac{\partial q_1}{ \partial t } + \frac{\partial^2 q_1 }{ \partial x^2 } -  \left(2\left(|q_1|^2 +|q_2|^2+ |q_3|^2 - \frac{\rho^2}{2} \right) q_1(x,t) + ( q_2^2 -2q_1q_3)  q_3^*(x,t)+\frac{\rho^2}{2} q_1\right) =0, \\
i \frac{\partial q_2}{ \partial t } +\frac{\partial^2 q_2 }{ \partial x^2 } -  \left(2\left(|q_1|^2+|q_2|^2 + |q_3|^2-\frac{\rho^2}{2}\right) q_2(x,t)-(q_2^2 -2 q_1  q_3) q_2^*(x,t)  +\frac{\rho^2}{2} q_2\right) =0, \\
i \frac{\partial q_3}{ \partial t } + \frac{\partial^2 q_3 }{ \partial x^2 } -  \left (2 \left(|q_1|^2+|q_2|^2 + |q_3|^2-  \frac{\rho^2}{2} \right) q_3(x,t)  +(q_2^2 -2q_1 q_3) q_1^*(x,t)+  \frac{\rho^2 }{2}  q_3 \right ) =0.
\end{split}\end{equation}

\subsection{Jost solutions and the $t$-dependence of the scattering matrix}

Let us introduce the Jost solutions for the CBC case. To this end we first diagonalize $U_\pm$:
\begin{equation}\label{eq:upm0}\begin{split}
\hat{\phi}_{0,\pm } U_\pm \phi_{0,\pm} = - \mathcal{J}(\lambda) = -z(\lambda) J, \qquad
\phi_{0,\pm} = \left(\begin{array}{cccc} q_{3,\pm} & q_{2,\pm} & q_{2,\pm} & q_{3,\pm} \\ - q_{2,\pm} & q_{3,\pm}^* & q_{3,\pm}^* & - q_{2,\pm} \\
0 & \lambda - z(\lambda) & \lambda + z(\lambda) & 0 \\ \lambda - z(\lambda) & 0 & 0 & \lambda + z(\lambda)  \end{array}\right)
\end{split}\end{equation}
where $z(\lambda) = \sqrt{\lambda^2 - \rho^2}$ and $\hat{\phi}_{0,\pm } = (\phi_{0,\pm})^{-1}$.

Next we introduce the Jost solutions specifying their asymptotics for $x\to \pm \infty$ and the scattering matrix $T(t,\lambda)$ as follows:
\begin{equation}\label{eq:Jost0}\begin{split}
 \lim_{x\to -\infty} \phi(x,t,\lambda) = \hat{\phi}_{0,- } e^{-i \mathcal{J}(\lambda) x}, &\qquad
\lim_{x\to \infty} \psi(x,t,\lambda) = \hat{\phi}_{0,+ } e^{-i \mathcal{J}(\lambda) x}, \\
 T(t,\lambda) &:= \psi^{-1} \phi(x,t,\lambda).
\end{split}\end{equation}
Since $L \psi(x,t,\lambda)=0$ and  $L \phi(x,t,\lambda)=0$ it is easy to check that
\begin{equation}\label{eq:TT}\begin{split}
 i \frac{\partial \hat{\psi} \phi}{ \partial x } = \hat{\psi}(Q- \lambda J) \phi(x,t,\lambda) -\hat{\psi}(Q- \lambda J) \phi(x,t,\lambda) = 0,
\end{split}\end{equation}
i.e. the scattering matrix $T(\lambda, t)$ does not depend on $x$.

Formally, the definition of the scattering matrix $T(t,\lambda)$ is the same as in VBC case, but its properties are substantially different.
Thus the asymptotic operators have purely continuous spectrum $\mathfrak{s}$ which fills up the segments:
\begin{equation}\label{eq:2.19}\begin{split}
 \mathfrak{s} = ( -\infty, -\rho] \cup [\rho, \infty).
\end{split}\end{equation}

The Lax operator has the same continuous spectrum, however it may have also discrete eigenvalues $\lambda_k$
in the lacuna $-\rho < \lambda_k < \rho$.

Let us now derive the $t$-dependence of the scattering matrix. To this end we need  the $M$-operator:
\begin{equation}\label{eq:13.2'n}\begin{split}
 M_{\rm MNLS}\phi &\equiv \frac{\partial \phi}{ \partial t} + \left( V_0 (x,t) + \lambda Q - \lambda^2 J\right) \phi(x,t,\lambda)= \phi(x,t,\lambda) C(\lambda).
\end{split}\end{equation}
We also need the limits for $x\to \pm \infty$, namely:
\begin{equation}\label{eq:13.2''}\begin{split}
 \lim_{x\to \pm \infty} V_0(x,t) &= 0 ; \\
 M_{\rm MNLS, -}\phi_-  & = i \frac{\partial \phi_{ -}}{ \partial t} +  \lambda  (Q_{-} - \lambda J) \phi_{-}; \qquad
 \phi_{ -} = \hat{\phi}_{0,-} e^{-i \mathcal{J}x} .
\end{split}\end{equation}

In fact the compatibility condition requires that
\begin{equation}\label{eq:13.3cn}\begin{split}
 M_{\rm MNLS} \phi(x,t,\lambda) = \phi(x,t,\lambda) C_{\rm MNLS}(\lambda),
\end{split}\end{equation}
where $C_{\rm MNLS}(\lambda)$ is an appropriate, yet undetermined matrix.
By considering the limit of (\ref{eq:13.3cn}) for $x\to -\infty$, we obtain
\begin{equation}\label{eq:Mm}\begin{split}
 M_{\rm MNLS,-} \phi_{-} = \left( i \frac{\partial }{ \partial t} +\lambda U_-(\lambda) \right) \hat{\phi}_{0,-}e^{-i \mathcal{J}x}
 = \hat{\phi}_{0,-}e^{-i \mathcal{J}x} C_{\rm MNLS}(\lambda),
\end{split}\end{equation}
where
\begin{equation}\label{eq:Cla}\begin{split}
 C_{\rm MNLS}(\lambda) = -\lambda  \mathcal{J}(\lambda).
\end{split}\end{equation}
Next, let us compute the limit of (\ref{eq:13.2''}) for $x\to \infty$. We have:
\begin{equation}\label{eq:Tt}\begin{split}
 M_{\rm MNLS,+} \phi_{+} &= \left( i \frac{\partial }{ \partial t} +\lambda U_+(\lambda) \right)\hat{\phi}_{0,+}e^{-i \mathcal{J}x} T(\lambda, t) \\
 & = \hat{\phi}_{0,+}e^{-i \mathcal{J}x} T(\lambda,t) C_{\rm MNLS}(\lambda).
\end{split}\end{equation}
i.e.,
\begin{equation}\label{eq:u0p}\begin{split}
 \hat{\phi}_{0,+} e^{-i \mathcal{J}x} \left( i \frac{\partial T}{ \partial t} - \lambda \mathcal{J} T(\lambda,t) \right)
 = - \hat{\phi}_{0,+} e^{-i \mathcal{J}x} T(\lambda,t) \lambda  \mathcal{J} .
\end{split}\end{equation}
Then, for the scattering matrix $T(t,\lambda)$ we obtain the linear equation:
\begin{equation}\label{eq:Ttt}\begin{split}
 i \frac{\partial T}{ \partial t} = \lambda  [\mathcal{J}, T(\lambda,t)].
\end{split}\end{equation}

Quite analogously we may consider any generic member of the MNLS hierarchy :
\begin{equation}\label{eq:13.2A}\begin{split}
 M_N\phi \equiv \frac{\partial \phi}{ \partial t} + \left( \sum_{k=0}^{N-2}V_k (x,t)\lambda^k + \lambda^{N-1} (Q- \lambda J)\right) \phi(x,t,\lambda)=\phi(x,t,\lambda) C_N(\lambda).
\end{split}\end{equation}
We will also need the limits for $x\to \pm \infty$, namely:
\begin{equation}\label{eq:13.2''B}\begin{split}
 \lim_{x\to \pm \infty} V_k(x,t) &= 0, \qquad k = 1,2,\dots ,N-2; \\
 M_{N, \pm}\phi_{ \pm} & = i \frac{\partial \phi_{\pm}}{ \partial t} +  \lambda^{N-1} (Q_\pm - \lambda J) \phi_{ \pm}; \qquad
 \phi_{ -} = \hat{\phi}_{0,-} e^{-i \mathcal{J}x}.
\end{split}\end{equation}

The limit of (\ref{eq:13.2''B}) for $x\to -\infty$ gives:
\begin{equation}\label{eq:MmN}\begin{split}
 M_{N,-} \phi_{-} = \left( i \frac{\partial }{ \partial t} +\lambda^{N-1} U_{-}(\lambda ) \right) \hat{\phi}_{-}e^{-i \mathcal{J}x}
 = \hat{\phi}_{0,-}e^{-i \mathcal{J}x} C_N(\lambda),
\end{split}\end{equation}
i.e.
\begin{equation}\label{eq:Cla'}\begin{split}
 C_N(\lambda) = -\lambda^{N-1} \mathcal{J}(\lambda).
\end{split}\end{equation}
Next, the limit of (\ref{eq:13.2''B}) for $x\to \infty$ gives
\begin{equation}\label{eq:Tt'}\begin{split}
 M_{N,+} \phi_{+} &= \left( i \frac{\partial }{ \partial t} +\lambda^{N-1} U_{+}  \right)\hat{\phi}_{+}e^{-i \mathcal{J}x} T(\lambda, t) \\
 & = \hat{\phi}_{0,+}e^{-i \mathcal{J}x} \lambda^{N-1} T(\lambda,t) C_N(\lambda).
\end{split}\end{equation}
Thus:
\begin{equation}\label{eq:u0pN}\begin{split}
 \hat{\phi}_{0,+} e^{-i \mathcal{J}x} \left( i \frac{\partial T}{ \partial t} - \lambda^{N-1} \mathcal{J} T(\lambda,t) \right)
 = - \hat{\phi}_{0,+} e^{-i \mathcal{J}x} T(\lambda,t) \lambda^{N-1} \mathcal{J} .
\end{split}\end{equation}
The final result is a linear ODE for the scattering matrix $T(t,\lambda)$:
\begin{equation}\label{eq:Ttt'N}\begin{split}
 i \frac{\partial T}{ \partial t} = \lambda^{N-1} [\mathcal{J}, T(\lambda,t)].
\end{split}\end{equation}

\subsection{Fundamental analytic solutions for $sp(4)$.}

This case has been considered in details in several papers, see \cite{Wad, Wad06, prinari2}.

Let us fix up generic CBC which preserve the structure of symmetric C.I space. So:
\begin{equation}\label{eq:limQ}\begin{split}
 \lim_{x\to \pm \infty} Q(x,t) = Q_\pm, \qquad  \lim_{x\to \pm \infty}q_k(x,t) = q_k^\pm
\end{split}\end{equation}

First important condition concerns the spectrum of  the asymptotic operators. The asymptotic operators are given by:
\begin{equation}\label{eq:Lpm0}\begin{split}
 L_{\pm} \phi_{0,\pm} & \equiv \left( i \frac{\partial }{ \partial x } + U_{\pm} (\lambda) \right) \phi_{0,\pm} =0, \qquad
 U_{\pm}(\lambda)  = Q_\pm - \lambda J, \\
  Q_\pm &= \lim_{x\to \pm \infty} Q(x,t)  = \left(\begin{array}{cc} 0 & \q_\pm \\  -\q_\pm ^{\dagger} & 0     \end{array}\right) ,
\end{split}\end{equation}

\subsection{FAS of $L$ related to $sp(4)$. }

The starting point in developing the direct scattering transform of $L$ \eqref{eq:L} are the eigenfunctions (the so-called Jost solutions), determined uniquely by their  asymptotics for $x\to \pm \infty$, see eq. (\ref{eq:Jost0}) where also the definition of the scattering matrix is given. If we now introduce:
\begin{equation}\label{eq:Xpm}\begin{split}
 X_+(x,t,\lambda) = \psi(x,t,\lambda) e^{i \mathcal{J}(\lambda) x} \hat{\phi}_{0,+} , \qquad
 X_-(x,t,\lambda) = \phi(x,t,\lambda) e^{i \mathcal{J}(\lambda) x} \hat{\phi}_{0,-},
\end{split}\end{equation}
then it is not difficult to check that $X_\pm$ satisfy the equation:
\begin{equation}\label{eq:Xpm1}\begin{split}
 i \frac{\partial X_\pm}{ \partial x } + (Q(x,t) - Q_\pm) X_\pm (x,t,\lambda) +
 \left[ Q_\pm - \lambda J, X_\pm (x,t,\lambda) \right] =0.
\end{split}\end{equation}
Multiplying eq. (\ref{eq:Xpm1}) by $\hat{\phi}_{0,\pm}$ on the left and by $\phi_{0,\pm}$ on the
right we obtain:
\begin{equation}\label{eq:Xpm2}\begin{split}
 i \frac{\partial \tilde{X}_\pm}{ \partial x }& + \tilde{U}_\pm(x,t,\lambda)  \tilde{X}_\pm (x,t,\lambda) -
 \left[ \mathcal{J}(\lambda), \tilde{X}_\pm (x,t,\lambda) \right] =0, \\
 \tilde{X}_+ &=  \hat{\phi}_{0,+} \psi(x,t,\lambda) e^{i \mathcal{J}(\lambda) x}, \qquad
  \tilde{X}_- =  \hat{\phi}_{0,-} \phi(x,t,\lambda) e^{i \mathcal{J}(\lambda) x}.
\end{split}\end{equation}
where $\mathcal{J}(\lambda) = z(\lambda) J$  and
\begin{equation}\label{eq:tilU}\begin{split}
\tilde{U}_\pm(x,t,\lambda) = \hat{\phi}_{0,\pm}(Q(x,t) - Q_\pm) \phi_{0,\pm} .
\end{split}\end{equation}

From eqs. (\ref{eq:Xpm2}) there follow the following integral equations for the Jost solutions:
\begin{equation}\label{eq:Jost1}\begin{split}
 \tilde{X}_\pm = \openone + i \int_{\pm \infty}^{x} dy\; e^{-i \mathcal{J}(\lambda) (x-y) } \tilde{U}_\pm (y,t,\lambda)
 \tilde{X}_\pm (y,t,\lambda)  e^{i \mathcal{J}(\lambda) (x-y) } ,
\end{split}\end{equation}
or in components we have:
\begin{equation}\label{eq:Jost2}\begin{split}
 (\tilde{X}_\pm)_{jk} = \delta_{jk} + i \int_{\pm \infty}^{x} dy\; e^{-i (\mathcal{J}_j -\mathcal{J}_k)  (x-y) }
 \left( \tilde{U}_\pm (y,t,\lambda) \tilde{X}_\pm (y,t,\lambda)\right)_{jk}  ,
\end{split}\end{equation}
It is natural to assume that the potential $Q(x,t)$ is smooth enough and that  $Q(x,t)- Q_\pm$ tend to 0
for $x\to \pm \infty$ faster than any polynomial of $x$. Therefore eqs. (\ref{eq:Jost2}) have solutions for all
$\lambda$, for which $\im (\mathcal{J}_j -\mathcal{J}_k)=0 $. Then the exponential factors in (\ref{eq:Jost1}) are
bounded and the integrals in the right hand side of (\ref{eq:Jost1}) converge due to the above condition on $Q(x,t)$.
Thus the Jost solutions of $L$ are well defined on the lines in the complex $\lambda$-plane for
which  $\im (\mathcal{J}_j -\mathcal{J}_k)=0 $, which constitute the continuous spectrum of $L$.

 The construction of FAS  is possible using Shabat's method. It consists of modifying the integral equations (\ref{eq:Jost2}) into:

The integral equations (\ref{eq:Jost1}) and (\ref{eq:Jost2}) give rise to two FAS $\chi^+(x,t,\lambda)$ and $\chi^-(x,t,\lambda)$.
It is well known that any two fundamental solutions of the same operator $L$ are linearly related. That means that we can
find the relations between $\chi^\pm(x,t,\lambda)$ and the Jost solutions of $L$. This can be done by comparing their asymptotics
for $x\to \pm \infty$ with the asymptotics of the Jost solutions. Skipping the details we obtain:
\begin{equation}\label{eq:chipm}\begin{split}
\chi^+(x,t,\lambda) = \phi (x,t,\lambda) S^+(t,\lambda) = \psi (x,t,\lambda) T^-(t,\lambda) D^+(\lambda), \\
\chi^-(x,t,\lambda) = \phi (x,t,\lambda) S^-(t,\lambda) = \psi (x,t,\lambda) T^+(t,\lambda) D^-(\lambda),
\end{split}\end{equation}
where the factors $S^\pm (t,\lambda)$, $T^\pm (t,\lambda)$ and $D^\pm (\lambda)$ are related to the scattering matrix $T (t,\lambda)$ by:
\begin{equation}\label{eq:gaus}\begin{split}
T (t,\lambda) = T^- (t,\lambda) D^+ (\lambda) \hat{S}^+ (t,\lambda) = T^+ (t,\lambda) D^- (\lambda) \hat{S}^- (t,\lambda).
\end{split}\end{equation}

 The construction of FAS  is possible using Shabat's method. It consists of modifying the integral equations (\ref{eq:Jost2}) into:
\begin{equation}\label{eq:FAS1}\begin{aligned}
(\tilde{Y}_+)_{jk} &=  i \int_{ \infty}^{x} dy\; e^{-i (\mathcal{J}_j -\mathcal{J}_k)  (x-y) }
 \left( \tilde{U}_+ (y,t,\lambda) \tilde{Y}_+ (y,t,\lambda)\right)_{jk}  , &\quad j &<k;\\
 (\tilde{Y}_+)_{jk} &= \delta_{jk} + i \int_{- \infty}^{x} dy\; e^{-i (\mathcal{J}_j -\mathcal{J}_k)  (x-y) }
 \left( \tilde{U}_- (y,t,\lambda) \tilde{Y}_+ (y,t,\lambda)\right)_{jk}  ,&\quad j & \geq k;
\end{aligned}\end{equation}
and
\begin{equation}\label{eq:FAS2}\begin{aligned}
(\tilde{Y}_-)_{jk} &= \delta_{jk} + i \int_{ -\infty}^{x} dy\; e^{-i (\mathcal{J}_j -\mathcal{J}_k)  (x-y) }
 \left( \tilde{U}_- (y,t,\lambda) \tilde{Y}_- (y,t,\lambda)\right)_{jk}  , &\quad j & \geq k;\\
 (\tilde{Y}_-)_{jk} &=  i \int_{ \infty}^{x} dy\; e^{-i (\mathcal{J}_j -\mathcal{J}_k)  (x-y) }
 \left( \tilde{U}_+ (y,t,\lambda) \tilde{Y}_- (y,t,\lambda)\right)_{jk}  ,&\quad j & < k;
\end{aligned}\end{equation}

Let us note that from the integral equations (\ref{eq:FAS1}) and (\ref{eq:FAS2}) it follows that the factors $S^+(t,\lambda)$ and
$T^+(t,\lambda)$ are upper-triangular with units on the diagonal; likewise, $S^-(t,\lambda)$ and $T^-(t,\lambda)$ are lower-triangular
with units on the diagonal. The matrices $D^\pm (\lambda)$ are diagonal. As we will find below, $D^\pm (\lambda)$ are time independent;
they are generating functional of the integrals of motion of the corresponding NLEE. Keeping in mind that the Jost solutions, as well
as the FAS of $L$ must belong to the group $SP(2r)$ we find that the factors $S^\pm (t,\lambda)$, $T^\pm (t,\lambda)$ and $D^\pm (\lambda)$
must have the form:.
\begin{equation}\label{eq:gaus0}\begin{aligned}
S^\pm (t,\lambda) &= \exp \left( \sum_{\alpha\in \Delta_1^+}^{} \btau^\pm_\alpha E_{\pm \alpha} \right), \qquad S^+ = \left(\begin{array}{cc} \openone & s_+ \\
0 & \openone  \end{array}\right), \qquad  \qquad S^- = \left(\begin{array}{cc} \openone & 0 \\ s_- & \openone  \end{array}\right),\\
 T^\pm (t,\lambda) &= \exp \left( \sum_{\alpha\in \Delta_+}^{} \brho^\pm_\alpha E_{\pm \alpha} \right), \qquad T^+ = \left(\begin{array}{cc} \openone & \tau_+ \\
0 & \openone  \end{array}\right), \qquad  \qquad T^- = \left(\begin{array}{cc} \openone & 0 \\ \tau_- & \openone  \end{array}\right), \\
D^\pm (\lambda) & = \exp \left( d_1^\pm (\lambda) H_1 + d_2^\pm (\lambda) H_2  + f_\beta^\pm (\lambda) E_\beta + f_{-\beta}^\pm (\lambda) E_{-\beta} \right)  ,
\end{aligned}\end{equation}
where $\beta =e_1 -e_2$.
The problem of splitting the scattering matrix into triangular and diagonal factors (\ref{eq:gaus}) is known also as Gauss decomposition.
In the case of symmetric spaces we have to deal with the generalized Gauss decompositions; namely all factors are block- triangular, or block-diagonal.
It has unique solution for all simple Lie algebras, see e.g. the appendix of \cite{ContM}. As a result all coefficients $\tau^\pm (t,\lambda)$,
$\rho^\pm (t,\lambda)$ and $d_j^\pm (\lambda)$ can be expressed explicitly through the matrix elements of the scattering matrix $T(t,\lambda)$.

From eqs. (\ref{eq:u0pN}) it is easy to find the $t$ dependence of the Gauss factors of $T(\lambda,t)$:
\begin{equation}\label{eq:Spmt}\begin{aligned}
 i \frac{\partial S^\pm}{ \partial t} &= \lambda^{N-1} [\mathcal{J}, S^\pm(\lambda,t)], &\quad
 i \frac{\partial T^\pm}{ \partial t} &= \lambda^{N-1} [\mathcal{J}, T^\pm(\lambda,t)] , \qquad
 i \frac{\partial D^\pm}{ \partial t} = 0.
\end{aligned}\end{equation}

We also find:
\begin{equation}\label{eq:chilainf}\begin{split}
\lim_{\lambda \to \infty} \chi^\pm(x,t,\lambda) e^{i J\lambda x}  = \openone.
\end{split}\end{equation}

\subsection{Minimal sets of scattering data}

Below we assume that the Lax operator does not have discrete spectrum.
As it is well known \cite{ZMNP, ContM, Basic} the minimal sets of scattering data are determined by the
pairs of triangular factors $S^+(t,\lambda)$,  $S^-(t,\lambda)$ or $T^+(t,\lambda)$,  $T^-(t,\lambda)$ of the Gauss
decompositions of the scattering matrix $T(t,\lambda)$ (\ref{eq:gaus0}). The diagonal factors $D^\pm(\lambda)$
can be recovered from them using their analyticity properties. The triangular factors can be recovered by
\begin{equation}\label{eq:scattdata}\begin{split}
 \tau^\pm _\alpha (\lambda) := &\left\langle \hat{S}^\pm  [ \mathcal{J}, S^\pm], E_{\mp \alpha} \right\rangle , \qquad
\rho^\pm _\alpha (\lambda):= \left\langle \hat{T}^\mp  [ \mathcal{J}, T^\mp], E_{\pm \alpha} \right\rangle ,
\end{split}\end{equation}
where $\langle X, Y \rangle$ denotes the Cartan-Killing form of the Lie algebra, see Appendix \ref{A1}.

\section{Wronskian relations for $L$}

\subsection{Wronskian relations for $Q_x$}
The importance of the Wronskian relations for the analysis of the mappings $\mathcal{F}: Q(x,t) \to \mathcal{T}$ between
the potential of $L$ and the scattering data has been noted long ago by Calogero and Degasperis \cite{CaDe1, CaDe2}.
They were based on the basic relations
\begin{equation}\label{eq:CaDe}\begin{split}
\left.  i \left( \hat{\psi} J \psi \right) \right|_{x=-\infty}^\infty &=
-\int_{-\infty}^{\infty} \hat{\psi} [J, Q(x,t)] \psi \; dx, \\
\left.  i \left( \hat{\psi}  J \delta\psi \right) \right|_{x=-\infty}^\infty &=
-\int_{-\infty}^{\infty} \hat{\psi} \delta Q(x,t) \psi \; dx.
\end{split}\end{equation}
where $\psi(x,t,\lambda)$ are the Jost solutions of the Lax operator.
Calogero and Degasperis \cite{CaDe1, CaDe2} also generalized these relations which allowed them to describe
the classes of B\"acklund transformations for the relevant NLEE.

However, their approach cannot be applied directly for the equations with CBC.
The difficulties come from the fact that the asymptotics of the Jost solutions (\ref{eq:Jost0})
are more complicated than those of the VBC ones. In addition, the integrals on the right-hand
sides of (\ref{eq:CaDe}) are divergent due to the fact that $Q(x,t)$ has a non-zero limit at $x\to \pm \infty$.
 Here we propose generalizations of the Calogero and Degasperis approach which allows one to treat CBC also.
One of the important facts is that we are using the FAS instead of the Jost solutions.
The second issue is that we use a modification of (\ref{eq:CaDe}), namely:
\begin{equation}\label{eq:11.1}\begin{split}
\left.  i \left( \hat{\chi}^\pm (Q - \lambda J) \chi^\pm (x,t,\lambda) \right) \right|_{x=-\infty}^\infty &=
\int_{-\infty}^{\infty} \hat{\chi}^\pm iQ_x \chi^\pm (x,t,\lambda) \; dx,
\end{split}\end{equation}

Indeed, the l.h.side of (\ref{eq:11.1}) can be expressed using (\ref{eq:chipm}) as follows:
\begin{equation}\label{eq:8.12}\begin{split}
& \lim_{x\to \infty} i \left( \hat{\chi}^\pm (Q - \lambda J) \chi^\pm \right)= i \hat{D}^\pm  \hat{T}^\mp \mathcal{J}(\lambda)  T^\mp (t,\lambda) D^\pm(\lambda),
\end{split}\end{equation}
and
\begin{equation}\label{eq:8.13}\begin{split}
& \lim_{x\to -\infty} i \left( \hat{\chi}^\pm (Q - \lambda J) \chi^\pm \right) = -i \hat{S}^\mp  \mathcal{J}(\lambda)  S^\pm (t,\lambda).
\end{split}\end{equation}
In a similar manner, for the second pair of FAS we have:
\begin{equation}\label{eq:8.12'}\begin{split}
& \lim_{x\to \infty} i \left( \hat{\chi'}^\pm (Q - \lambda J) \chi^{\pm,\prime} \right)= i \hat{T}^\mp  \mathcal{J}(\lambda)  T^\mp (t,\lambda) ,
\end{split}\end{equation}
and
\begin{equation}\label{eq:8.13'}\begin{split}
& \lim_{x\to -\infty} i \left( \hat{\chi}^{\pm,\prime} (Q - \lambda J) \chi^{\pm,\prime} \right)= i \hat{D}^\pm  \hat{S}^\pm  \mathcal{J}(\lambda)  S^\pm (t,\lambda)D^\pm.
\end{split}\end{equation}
Let us now multiply both sides of (\ref{eq:11.1}) by $E_\alpha$ and take a Killing form with $E_{\mp\alpha}$.
The left hand sides become:
\begin{equation}\label{eq:11.1'}\begin{split}
 \left. \left\langle i \left( \hat{\chi}^\pm (Q - \lambda J) \chi^\pm \right), E_\alpha \right\rangle \right|_{x=-\infty}^\infty &=
\int_{-\infty}^{\infty} \left\langle iQ_x , \chi^\pm E_\alpha \hat{\chi}^\pm  \right\rangle \; dx, \\
 & = i \biglb   Q_x , e_\alpha^\pm (x,\lambda) \bigrb _0,
\end{split}\end{equation}
where $\left\langle  X, Y \right\rangle $ is the Killing form on $\mathfrak{g}$ and
\begin{equation}\label{eq:11.3}\begin{split}
e_\alpha^\pm (x,t,\lambda) & = \pi_J \chi^\pm E_\alpha \hat{\chi}^\pm (x,t,\lambda), \qquad \pi_J = \ad_J^{-1} \ad_J, \\
 \biglb X, Y \bigrb_0 &= \int_{-\infty}^{\infty} \left\langle  X_x, Y \right\rangle dx ,
\end{split}\end{equation}
 Obviously $ \biglb X_x , Y \bigrb_0 $
is the skew-scalar product.
The limits in the l.h.side must be expressed by the scattering data, {\it and now the limits $Q_\pm$ do not show up}.

From \eqref{eq:11.1'} with \eqref{eq:8.12}, \eqref{eq:8.13} and the definition of the scattering data we obtain
\begin{equation}\label{eq:9.6}\begin{aligned}
\pm \alpha(\mathcal{J}(\lambda))  \tau_\alpha^\pm (\lambda,t) & = \biglb Q_x, e^\pm_{\mp \alpha}(x,\lambda)\bigrb_0, \quad
\mp e^{\pm (\vec{d}^\pm(\lambda), \alpha) } \alpha(\mathcal{J}(\lambda))  \rho_\alpha^\mp (\lambda,t) = \biglb Q_x, e^\pm_{\pm \alpha}(x,\lambda)\bigrb_0,
\end{aligned}\end{equation}
Similarly, using the asymptotics for $\chi^{\pm,\prime}$ we have:
\begin{equation}\label{eq:9.4}\begin{aligned}
\mp \alpha(\mathcal{J}(\lambda))  \rho_\alpha^\mp (\lambda,t) & = \biglb Q_x, e^{\pm,\prime}_{\pm \alpha}(x,\lambda)\bigrb_0, \quad
\pm e^{\pm (\vec{d}^\pm(\lambda), \alpha) } \alpha(\mathcal{J}(\lambda))  \tau_\alpha^\pm (\lambda,t) = \biglb Q_x, e^{\pm,\prime}_{\mp \alpha}(x,\lambda)\bigrb_0,
\end{aligned}\end{equation}

The r.h.side of (\ref{eq:11.1}) provides the skew-scalar product between $Q_x$ and the corresponding `squared solutions` of $L$:
\begin{equation}\label{eq:epmbe}\begin{split}
 e_{\pm \beta}^{\pm} =  \pi_J \chi^\pm E_{\pm \beta} \hat{\chi}^\pm            , \qquad
 e_{\pm \beta}^{\pm,\prime} = \pi_J \chi^{\pm,\prime} E_{\pm \beta} \hat{\chi}^{\pm,\prime}.
\end{split}\end{equation}
Indeed, from eqs. (\ref{eq:9.6}) we get the following relations:
\begin{equation}\label{eq:9.5'}\begin{aligned}
\mp \alpha(\mathcal{J})(\lambda) \rho_\alpha^\mp (\lambda,t) &= \left\langle \mathcal{J}(\lambda), T^\mp E_{\pm \alpha} \hat{T}^\mp (\lambda) \right\rangle, \quad
\mp \alpha(\mathcal{J})(\lambda) \tau_\alpha^\pm (\lambda,t)=
\left\langle \mathcal{J}(\lambda), S^\pm E_{\mp \alpha} \hat{S}^\pm (\lambda) \right\rangle,
\end{aligned}\end{equation}

\subsection{Wronskian relations for $\delta Q$}
We consider special variations $\delta Q$ which preserve the characteristic polynomial of $U_\pm$, i.e.
\begin{equation}\label{eq:13.1}\begin{split}
 Q_\pm + \delta Q_\pm - \lambda J = - \widehat{\tilde{u}}_{0,\pm} \mathcal{J}(\lambda) \tilde{u}_{0,\pm},
\end{split}\end{equation}
which is obvious, since we have assumed that $  Q_\pm=$ constant.
For the Wronskian relations we need also the equation for $\delta \chi^\pm$:
\begin{equation}\label{eq:13.3a}\begin{split}
 i \frac{\partial \delta \chi^\pm  }{ \partial x } + (Q -\lambda J) \delta \chi^\pm  (x,t,\lambda) + \delta Q \chi^\pm (x,t,\lambda)=0
\end{split}\end{equation}
Then we consider
\begin{equation}\label{eq:13.3}\begin{split}
 \left. i \hat{\chi}^\pm  \delta \chi^\pm  (x,t,\lambda) \right|_{-\infty}^\infty & = i \int_{-\infty}^{\infty} dx \; \left( \hat{\chi}^\pm _x \delta \chi
 +\hat{\chi}^\pm  (\delta \chi^\pm )_x \right) \\
 &=  - \int_{-\infty}^{\infty} dx \; \hat{\chi}^\pm  \delta Q \chi^\pm (x,t,\lambda).
\end{split}\end{equation}
Multiplying eq. (\ref{eq:13.3}) on the right by $E_\alpha$ and taking the Killing form we find:
\begin{equation}\label{eq:13.4}\begin{split}
  \left. \left \langle  i \hat{\chi}^\pm \delta \chi^\pm (x,t,\lambda) , E_\alpha \right \rangle \right|_{-\infty}^\infty & =
 -  \int_{-\infty}^{\infty} dx \; \left \langle  \hat{\chi}^\pm \delta Q \chi^\pm(x,t,\lambda), E_\alpha \right \rangle \\
  &= \biglb \ad_J^{-1} \delta Q , e_\alpha^\pm (x,\lambda) \bigrb.
\end{split}\end{equation}
where $\biglb X,Y \bigrb = \int_{-\infty}^{\infty} \; dx \biglb X, [J, Y] \bigrb $.
Thus from eqs. (\ref{eq:13.4}) we get the following relations:
\begin{equation}\label{eq:12.5'}\begin{aligned}
i \delta \rho_\alpha^\pm (\lambda,t) e^{\pm (\vec{d}^\pm, \alpha)} & = \biglb \ad_J^{-1} \delta Q, e^\pm_{\pm \alpha}(x,\lambda)\bigrb, &\quad
\delta \rho_\alpha^\pm (\lambda,t) &= \left\langle  \hat{T}^\mp (\lambda) \delta T^\mp, E_{\pm \alpha} \right\rangle, \\
i \delta \tau_\alpha^\pm (\lambda,t)  &= -\biglb \ad_J^{-1}\delta Q, e_{\mp \alpha}^{\pm} \bigrb, &\quad \delta \tau_\alpha^\pm (\lambda,t)  &=
\left\langle \hat{S}^\pm (\lambda) \delta S^\pm, E_{\mp \alpha}  \right\rangle,
\end{aligned}\end{equation}
and
\begin{equation}\label{eq:12.6'}\begin{aligned}
i \delta \rho_\alpha^\pm (\lambda,t) & = \biglb \ad_J^{-1} \delta Q, e^{\pm,\prime}_{\pm \alpha}(x,\lambda)\bigrb, &\quad
\delta \rho_\alpha^\pm (\lambda,t) &= \left\langle  \hat{T}^\mp (\lambda) \delta T^\mp , E_{\pm \alpha}  \right\rangle, \\
i \delta \tau_\alpha^\pm (\lambda,t) e^{\pm (\vec{d}^\pm, \alpha)}   &= -\biglb \ad_J^{-1} \delta Q, e_{\mp \alpha}^{\pm,\prime} \bigrb, &\quad
\delta \tau_\alpha^\pm (\lambda,t)  &= \left\langle \hat{S}^\pm (\lambda) \delta S^\pm , E_{\mp \alpha}  \right\rangle.
\end{aligned}\end{equation}

This generalized Wronskian relations provide the basis for analyzing the mapping between the potential $Q(x,t)$ (respectively, its variation $\delta Q(x,t)$)
and the scattering data (respectively, the variation of the scattering data). In the next sections we shall see, that $\rho_\alpha^\pm$ and  $\tau_\alpha^\pm$
(resp. $\delta\rho_\alpha^\pm$ and  $\delta\tau_\alpha^\pm$) provide the expansion coefficients of $Q_x$ (resp. $\delta Q(x,t)$) over the squared
solutions.


\section{The MNLS hierarchy with CBC  }
As we mentioned above, the $x$-derivatives $Q_x$ of the potentials with CBC {\bf vanish} for $x\to \pm \infty$. In other
words they are elements of linear spaces, and the `squared solutions` are proper tools for the generalized Fourier transform.

In addition we need the recursion operators which have the `squared solutions` as eigenfunctions.
Note that the potential $Q(x,t)$ and its derivative $Q_x$ are restricted to the image of the operator $\ad_J$. Thus the
recursion operator also must be restricted to the image of the operator $\ad_J$. This means that we have to split the
`squared solutions` as follows:
\begin{equation}\label{eq:spl}\begin{split}
 \mathcal{E}^\pm_\alpha (x,t,\lambda):= \chi^\pm E_\alpha \hat{\chi}^\pm (x,t,\lambda) = e^{\pm }_\alpha (x,t,\lambda) + e^{\pm, \rm d}_\alpha (x,t,\lambda),
\end{split}\end{equation}
where $e^{\pm, \rm d}_\alpha (x,t,\lambda) $ is block-diagonal matrix and $e^{\pm}_\alpha (x,t,\lambda) $ is block-off-diagonal matrix.

Then the derivation follows the well known steps. First,  ``squared solutions" obviously satisfy the equation
\begin{equation}\label{eq:Lea}\begin{split}
 i \frac{\partial \mathcal{E}^\pm_\alpha}{ \partial x } + [Q(x,t) - \lambda J, \mathcal{E}^{\pm}_\alpha (x,t,\lambda)] =0.
\end{split}\end{equation}
Insert the splitting (\ref{eq:spl}) into (\ref{eq:Lea}) and treat separately the diagonal and the off-diagonal
parts of $e^\pm_\alpha$. For the diagonal part we have:
\begin{equation}\label{eq:Led}\begin{split}
 i \frac{\partial e^{\pm,\rm d}_\alpha}{ \partial x } + [ Q(x,t),  e^{\pm }_\alpha (x,t,\lambda)]  =0,
\end{split}\end{equation}
 For the off-diagonal part we obtain:
\begin{equation}\label{eq:Lef}\begin{split}
i \frac{\partial e^{\pm }_\alpha}{ \partial x }
+ [ Q(x,t),  e^{\pm, \rm d}_\alpha (x,t,\lambda)] = \lambda [J, e^{\pm }_\alpha (x,t,\lambda)].
\end{split}\end{equation}
Now we apply $\ad_J^{-1}$ and obtain the formal expression for recursion operator $\Lambda_\epsilon$:
\begin{equation}\label{eq:Lae}\begin{split}
 \Lambda_\epsilon X &= \ad_J^{-1} \left( i \frac{\partial X}{ \partial x } +  i \left[ Q(x,t),
 \int_{\epsilon \infty}^{x}   [ Q(x',t) , X(x')] dx'  \right] \right)
\end{split}\end{equation}
where $\epsilon = +$ or $-$  and $X $ is an off-diagonal element from the symmetric space, such that $$\lim_{x\to \pm \infty} X =  0.$$
Acting with $\Lambda_\epsilon$ on the ``squared solutions" and making use of (\ref{eq:Led}), we obtain
\begin{equation}
     e^{\pm, \rm d}_\alpha (x,t,\lambda) =\lim_{x'\to \epsilon\infty} e^{\pm, \rm d}_\alpha (x',t,\lambda)
     +i \int_{\epsilon \infty} ^x[Q(x'),e^{\pm }_\alpha (x',t,\lambda)]\, dx',
\end{equation}
and
\begin{equation}\label{eq:Lae'}\begin{split}
\Lambda_\epsilon e^{\pm }_\alpha (x,t,\lambda) = \lambda e^{\pm }_\alpha (x,t,\lambda)  -
 \ad_J^{-1}\left[ Q(x,t),  \lim_{x'\to \epsilon \infty}  e^{\pm, \rm d}_\alpha (x',t,\lambda)\right].
\end{split}\end{equation}
Therefore the ``squared solutions" $e^{\pm }_\alpha (x,t,\lambda)$ will be eigenfunctions of $\Lambda_\epsilon$ if and
only if $$\lim_{x\to \epsilon \infty}  e^{\pm, \rm d}_\alpha (x,t,\lambda) =0. $$

Since $Q_x \to 0 $ for $x\to \pm \infty, $ we obtain the following:
\begin{align}\label{RecOp1}
  \Lambda_{\epsilon} [J, Q_x] & = i \ad_J^{-1}\left([J, Q_{xx}] + i[Q, \partial ^{-1} [Q,[J, Q_x]]\right) \nonumber  \\
   & = i Q_{xx}-i \ad_J^{-1}[Q, V_0^d]=i Q_{xx}-i2 [J,[Q,J(Q^2-Q_{\pm}^2) ]].
\end{align}
where we have taken into account that
\begin{equation}\label{V0d}
  V_{0,x}^d= - [Q,[J, Q_x]], \quad V_{0}^d=2J(Q^2 -Q_{\pm}^2 ).
\end{equation} The first equation is therefore
\begin{align}\label{HiEq1}
  [J, Q_t]= & \Lambda_{\epsilon} [J, Q_x],  \nonumber \\
  iQ_t =  & - [J,Q_{xx}]+2[Q,J(Q^2-Q_{\pm}^2 )],
\end{align} as already seen in \eqref{MNLS_CBC}.

The second equation of the hierarchy is
\begin{align}\label{HiEq2}
  [J, Q_t]= & \Lambda_{\epsilon}^2 [J, Q_x], \nonumber \\
  [J, Q_t]= & \Lambda_{\epsilon} \left(   i Q_{xx}-i2 [J,[Q,J(Q^2-Q_{\pm}^2) ]] \right),  \nonumber \\
   = &  i \ad_J^{-1} \left( i Q_{xxx}-2i[J,[Q,J(Q^2-Q_{\pm}^2) ]]_x \right) \nonumber  \\
    & +   i \ad_J^{-1} [Q, \partial^{-1}[Q, i Q_{xx} ] ] - 2i^2 \ad_J^{-1} [Q, \partial^{-1}[Q, [J,[Q,J(Q^2-Q_{\pm}^2) ]]] ].
\end{align}
One can verify easily that $\partial^{-1}[Q,  Q_{xx} ]=[Q,Q_x]$ and also, $M:=[Q, \partial^{-1}[Q, [J,[Q,J(Q^2-Q_{\pm}^2) ]]] ]$ is a block-diagonal matrix, so that $ \ad_J^{-1} M=  (\ad_J)M=[J,M]=0.$ Thus,
\begin{align}\label{HiEq3}
  [J, Q_t]= &  i^2 \ad_J \left(    Q_{xxx}-2[J,[Q,J(Q^2-Q_{\pm}^2) ]]_x \right) +   i^2 \ad_J  [Q, [Q,  Q_{x} ] ] , \nonumber \\
  Q_t= &  -  \left(    Q_{xxx}-2[J,[Q,J(Q^2-Q_{\pm}^2) ]]_x \right)  -  [Q, [Q,  Q_{x} ] ] , \nonumber  \\
  Q_t+ &    Q_{xxx}-2[J,[Q_x,J(Q^2-Q_{\pm}^2) ]]  -2[J,[Q,J(Q^2)_x  ]] +  [Q, [Q,  Q_{x} ] ] =0.
  \end{align}
Some further simplifications can be carried out in the following terms:
\begin{equation}\label{eq:A}\begin{split}
\mathfrak{a} &:= -2 \left[ J, [Q_x, J(Q^2 - Q_\pm^2)] \right] =  Q_x Q^2 + Q^2 Q_x - (Q_x Q_\pm^2 + Q_\pm^2 Q_x), \\
 \mathfrak{b}& :=  -2\left[ J, [Q, J(Q^2)_x] \right] =  Q_x Q^2 + 2 Q Q_x Q + Q^2 Q_x, \\
 \mathfrak{c} &:= [ Q, [Q, Q_x]] =  Q_x Q^2 - 2 Q Q_x Q + Q^2 Q_x;
\end{split}\end{equation}
The end result for the nonlinear part is therefore:
\begin{equation}\label{eq:ABC}\begin{split}
 \mathfrak{a}&+\mathfrak{b}+\mathfrak{c} = 3(Q_xQ^2 + Q^2 Q_x)  - (Q_x Q^2_\pm +Q_\pm^2 Q_x) ,
  \end{split}\end{equation} and the final form of the equation is
  \begin{equation}\label{mkdv}
      Q_t+     Q_{xxx} +3(Q_xQ^2 + Q^2 Q_x)  - (Q_x Q^2_\pm +Q_\pm^2 Q_x)=0.
  \end{equation}
This is a modified Korteweg-de Vries type equation related to C.I symmetric space SP(4)/SU(2).
\begin{remark}\label{rem:Lamb}
Some $e^{\pm }_\alpha (x,t,\lambda)$ can not be an eigenfunction of $\Lambda_\epsilon$, but convenient linear combination of
them are eigenfunctions.
In what follows we will concentrate on the main MNLS hierarchy, that is, we will consider the hierarchy of NLEE of the form:
\begin{equation}\label{eq:mnlH}\begin{split}
[J,Q_t] = \Lambda_{\varepsilon}^{N-1} [J, Q_x].
\end{split}\end{equation}
Obviously for $N=2$ eq. (\ref{eq:mnlH}) becomes the MNLS eq.; for $N=3$ we get the multicomponent modified Korteweg-de Vries equation \eqref{mkdv}.
\end{remark}

\section{Completeness of the Squared Solutions}\label{sec:6}

In this Section we will prove that the `squared solutions' are complete in the phase space $\mathcal{M}_{\rm reg}$,
which is the space of smooth functions taking values in the $\mathfrak{g}^{(1)}$. We will also derive
the expansions of $\ad_J^{-1} Q_x$ and $\ad_J^{-1} \delta Q$ over the squared solutions.

The Wronskian relations imply that the mapping $\mathcal{F}: \mathcal{M}_{\rm reg}\to \mathcal{T}$ can be viewed
as a generalization of Fourier transform.
The main result in this section is that the squared solutions
$e^\pm _{\alpha}(x,t,\lambda)$ form complete system of functions in $\mathcal{M}_{\rm reg}$.

First we introduce the Green functions $G^\pm (x,y,\lambda)$, which are analytic on the first (respectively second) sheet of the Riemann surface:
\begin{equation}\begin{split}\label{Magenta}
\setlength{\jot}{10pt}
G(x,y,\lambda)= \left\{ \begin{split}
    &  G^{+}(x,y,\lambda) , \quad \im z(\lambda) >0, \\
     & G^{-}(x,y,\lambda) , \quad \im z(\lambda) <0,     \\
 \end{split}  \right.
\end{split}\end{equation} where
\begin{equation}\label{eq:G40}\begin{aligned}
G^{\pm}(x,y,\lambda) &= \theta(x-y)G^{\pm}_1(x,y,\lambda) - \theta(y-x) G^{\pm}_2(x,y,\lambda), \qquad \lambda \in \mathbb{C}^{\pm},
 \\
G_1^{\pm}(x,y,\lambda)& = \sum_{\alpha\in \Delta_1^+ }  e_{\pm \alpha}^{\pm}(x,t,\lambda)\otimes e_{\mp \alpha}^{\pm}(y,t,\lambda) , \\
G^{\pm}_2(x,y,\lambda) &= \sum_{\alpha\in \Delta_0^+ }   e_{\mp \alpha}^{\pm}(x,t,\lambda)\otimes e_{\pm \alpha}^{\pm}(y,t,\lambda)  +
\sum_{k=1}^{2}  \Theta_k^{\pm}(x,\lambda)\otimes \Theta_k^{\pm}(y,\lambda)  ,
\end{aligned}\end{equation}

\begin{figure}
\begin{center}

\begin{tikzpicture}


\draw[->] (-3,0) -- (3,0);
\draw[->] (0,-3.5) -- (0,3.5);


\draw[blue,dashed] (-3.1,0.1)--(-1.75,0.1);
\draw[blue,dashed] (-3.1,-0.1)--(-1.75,-0.1);
\draw[blue,dashed] (3.1,0.1) arc (0:180:3.1);
\draw[blue,dashed] (-3.1,0.1) arc (180:360:3.1);
\draw[blue,dashed] (3.1,0.1)--(1.75,0.1);
\draw[blue,dashed] (-3.1,-0.1)--(-1.75,-0.1);
\draw[blue,dashed] (-1.75,-0.1) arc (-90:90:0.1);
\draw[blue,dashed] (1.75,0.1) arc (90:270:0.1);
\draw[blue,dashed] (3.1,-0.1)--(1.75,-0.1);


\draw (-1.7,2.0) node {$\gamma_\infty^+$};
\draw (-1.7,-2.0) node {$\gamma_\infty^+$};
\draw (-2.3,0.5) node {$\gamma_{0,l}^+$};
\draw (2.3,0.5) node {$\gamma_{0,r}^+$};

\draw (-0.25,-0.25) node {\small $O$};

\draw (-1.8,-0.25) node {\small $-\rho$};

\draw (1.8,-0.25) node {\small $\rho$};


\draw  (3,3)  circle(12pt)
node at  (3,3) {$\lambda$}; 

\draw(0,-3.7) node {\small {\bf (a)}};
\end{tikzpicture}  \quad
\begin{tikzpicture}


\draw[->] (-3.5,0) -- (3.5,0);
\draw[->] (0,-3.5) -- (0,3.5);


\draw[dashed] (3.1,0.1) arc (1:179:3.1);

\draw[dashed] (-3.1,0) arc (181:359:3.1);
\draw[dashed] (-3.1,0.1) -- (3.1,0.1);
\draw[dashed] (-3.1,-0.1) -- (3.1,-0.1);



\draw[thick ] (-3.1,0) -- (3.1,0); 




\draw  (-2.5,2.5) node {$\Gamma_\infty^+$};
\draw  (-2.5,-2.5) node {$\Gamma_\infty^-$};

\draw  (3.25,3.25)  circle(14pt)
node at  (3.25,3.25) {$z(\lambda)$}; 

\draw(0,-3.7) node {\small {\bf (b)}};
\end{tikzpicture}

\end{center}

  \caption{ The contour of integration $\gamma^+ = \gamma_\infty^+ \cup \gamma^+_{0,l} \cup \gamma^+_{0,r}$  where $\gamma^+_{\infty}$ consists of the infinite arcs; $  \gamma^+_{0,l}$ is the segment $(-\infty, -\rho]$, $\gamma^+_{0,r}$ is the segment $[\rho, \infty)$ and $\gamma_0^+ =\gamma^+_{0,l} \cup \gamma^+_{0,r} $. All these
  contours are on the first sheet of the Riemann surface in the $\lambda$-plane
  (left panel). The contour $\gamma^+$  is positively (counter-clockwise) oriented and maps to $\Gamma^+$ in the upper $z$ - plane on the right panel. An analogous contour $\gamma^-$ exists on the second sheet of the Riemann surface (not shown on the figure) which maps to $\Gamma^-$ in the lower $z$ - plane. The contours $\gamma_0$ on the left panel maps onto the real axis of the right panel.}
    \label{fig:gam}
\end{figure}
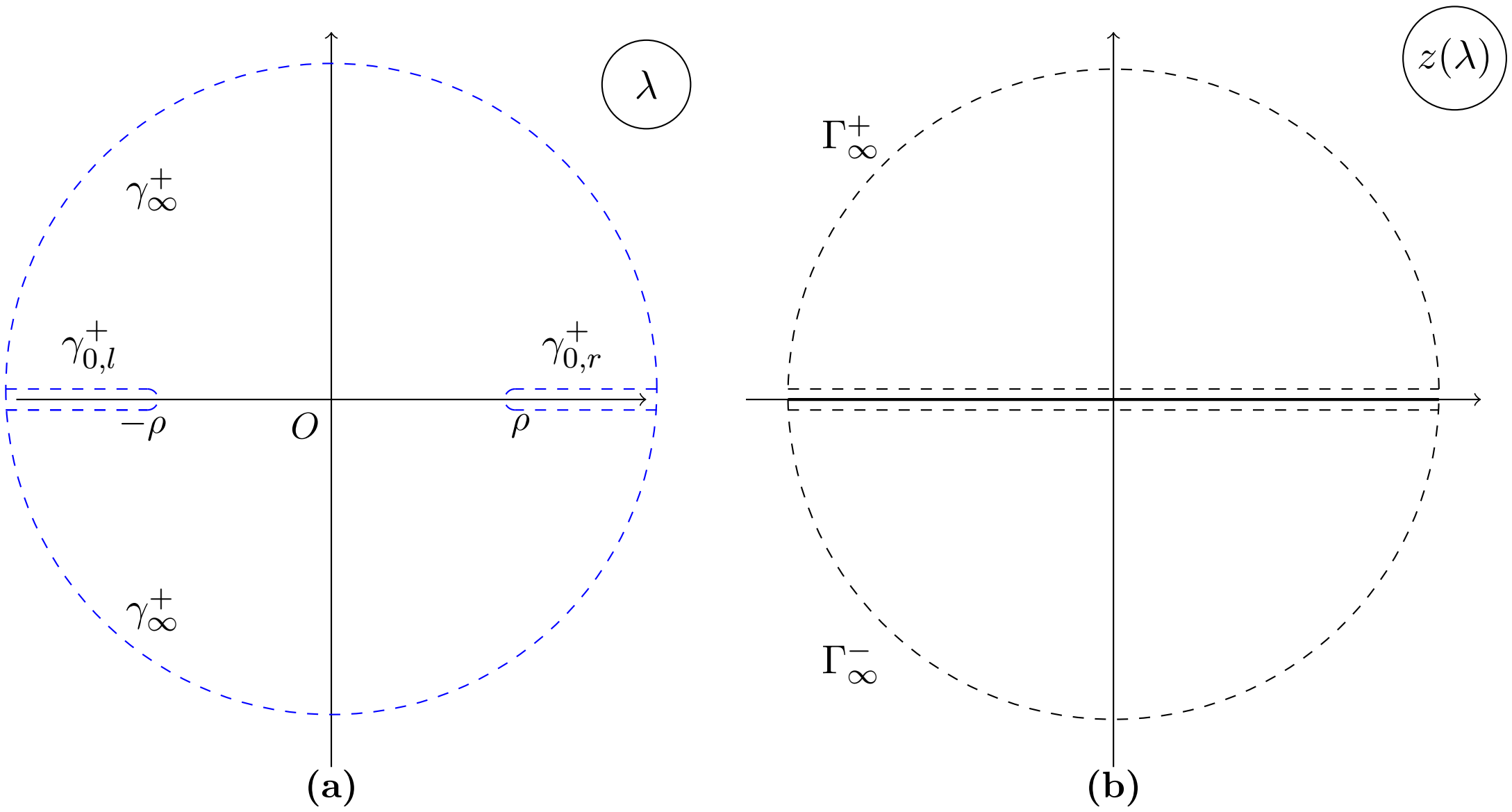

In order to prove the completeness relation  we will apply the contour integration  method on the following integral (see Fig. \ref{fig:gam}):
\begin{equation}\begin{split}\label{contour_Int}
 \mathcal{I} &= \frac{1}{2\pi i } \left( \oint_{\gamma^+} G^{+}(x,y,\lambda) d \lambda \right).
\end{split}\end{equation}

According to Cauchy's residue theorem we have
\begin{equation}\label{eq:I-res}\begin{split}
  \mathcal{I} =  \sum_{k=1}^{n} \left(\Res_{\lambda= \lambda_{k}}\,G^{+}(x,y,\lambda)\right) .
\end{split}\end{equation}
Note that the discrete spectrum of $L$ consists of the  discrete eigenvalues $ -\rho < \lambda_k < \rho$.

In (\ref{eq:I-res}) we evaluated $\mathcal{I}$ using Cauchy theorem. Now we  evaluate $\mathcal{I}$ integrating along the contours.

The right-hand side of (\ref{contour_Int}) can be split into two summands:
\begin{equation}\label{eq:Cont2}\begin{split}
  \mathcal{K} & = \frac{1}{2\pi i } \left( \oint_{\gamma_{\infty}} G^{+}(x,y,\lambda) d \lambda -
\oint_{\gamma_{-\infty}} G^{-}(x,y,\lambda) d \lambda .\right)
\end{split}\end{equation}
where $\gamma = \gamma_+\cup \gamma_-$, see Fig. \ref{fig:gam}.

Let us first simplify $\mathcal{K}$.
\begin{lemma}\label{lem:1}
 The following equalities hold true:
\begin{equation}\label{eq:lem1}\begin{split}
& \mbox{\rm (a)} \qquad G^{+}_1(x,y,\lambda) + G^{+}_2(x,y,\lambda) = G^{-}_1(x,y,\lambda) + G^{-}_1(x,y,\lambda).
\end{split}\end{equation}
\end{lemma}
\proof:
The proof is based on the simple observation that
\begin{align}
G^{\pm}_1(x,y,\lambda) + G^{\pm}_2(x,y,\lambda) =  \chi^{\pm}(x,\lambda)\otimes\chi^{\pm}(y,\lambda)\Pi\hat{\chi}^{\pm}(x,\lambda)\otimes\hat{\chi}^{\pm}(y,\lambda)
\end{align}
where
\begin{equation}\label{eq:Pi}\begin{split}
\Pi =  \sum_{\alpha \in \Delta_+}^{} \left( E_\alpha \otimes E_{-\alpha}  + E_{-\alpha} \otimes E_{\alpha}  \right) + \sum_{k=1}^{2} H_k \otimes H_k .
\end{split}\end{equation}
is the second Casimir operator for $\mathfrak{sp}(4)$. It has the important property
\begin{equation}\label{casimir}
\Pi(A\otimes B)=(B\otimes A) \Pi,\qquad \forall\; A,B\in SP(4).
\end{equation}
This is the contribution of the continuous spectrum of $L$ to the completeness relation.

Let us now evaluate $\mathcal{K}$ (see Fig. \ref{fig:gam}):
\begin{equation}\label{eq:K2b}\begin{split}
  \mathcal{K} & = \frac{1}{2\pi i } \left( \oint_{\gamma_\infty^+} G^{+}(x,y,\lambda) d \lambda -
\oint_{\gamma_\infty^-} G^{-}(x,y,\lambda) d \lambda \right)
 = \frac{1}{2\pi i } \left( \oint_{\gamma_\infty^+} G_{\rm as}^{+}(x,y,\lambda) d \lambda -
\oint_{\gamma_\infty^-} G_{\rm as}^{-}(x,y,\lambda) d \lambda \right) ,
\end{split}\end{equation}
where, using  and equation (\ref{eq:chilainf}) we obtain:
\begin{equation}\label{eq:epminf}\begin{split}
\lim_{\lambda \to \infty} e_{ \alpha}^{+}(x,t,\lambda) = e^{-i \lambda \alpha(J)x} E_\alpha, \qquad
\lim_{\lambda \to \infty} e_{ -\alpha}^{-}(x,t,\lambda) = e^{i \lambda \alpha(J)x} E_{-\alpha},
\end{split}\end{equation}
and the following asymptotic expressions:
\begin{equation}\label{eq:G12as}\begin{split}
\lim_{\lambda \to \infty} G_{1,\rm as}^{+}(x,y,\lambda)& = \sum_{\alpha\in \Delta_1^+ } e^{-i \lambda \alpha(J)(x -y)} E_\alpha \otimes E_{-\alpha} , \\
 \lim_{\lambda \to \infty} G_{1,\rm as}^{-}(x,y,\lambda) &= \sum_{\alpha\in \Delta_1^+ }  e^{i \lambda \alpha(J)(x -y)} E_{-\alpha} \otimes E_{\alpha} , \\
\lim_{\lambda \to \infty} G^{+}_{2,\rm as}(x,y,\lambda) &= \sum_{\alpha\in \Delta_1^+ }  e^{-i \lambda \alpha(J)(x -y)} E_{-\alpha} \otimes E_\alpha + \sum_{k=1}^{2}  H_k \otimes H_k   ,\\
\lim_{\lambda \to \infty} G^{-}_{2,\rm as}(x,y,\lambda) &= \sum_{\alpha\in \Delta_1^+ }  e^{i \lambda \alpha(J)(x -y)} E_{\alpha} \otimes E_{-\alpha}  +\sum_{k=1}^{2} H_k \otimes H_k   .
\end{split}\end{equation}
Now we have to insert eq. (\ref{eq:G12as}) into (\ref{eq:K2b}). Note that $G_{1,\rm as}^\pm$ and  $G_{2,\rm as}^\pm$ are entire functions of $\lambda$; they have no
singularities in $\lambda$. Therefore we can modify the contours. In fact we can deform the contours $\gamma_\infty^+$ and $\gamma_\infty^-$  so that they coincide with
real $\lambda$ axis pointing from $\infty$ to $-\infty$. Then the integrands become purely oscillating exponentials of $\lambda$ which are easily integrated to
Dirac delta functions. Thus for $\mathcal{K}$ we obtain:
\begin{equation}\label{eq:K22}\begin{split}
 \mathcal{K} = \Pi\; \delta(x -y), \qquad \Pi = \sum_{\alpha\in \Delta_1^+ }^{} \left( E_\alpha \otimes E_{-\alpha}  -   E_{-\alpha} \otimes E_{\alpha}  \right).
\end{split}\end{equation}

Note that $\Pi$ is the image of the operator $\ad_J$.

Thus we have evaluated the integral $\mathcal{I}$ in (\ref{contour_Int}) in two different ways.
The first answer is in the right hand side of (\ref{contour_Int}) as the sum of residues of the integrands.
The second answer is obtained as $\mathcal{K}$ by direct integration along the contours.
Equating the two answers we obtain the completeness relation in the following explicit form:
\begin{equation}\label{eq:CR}\begin{split}
&\sum_{\alpha\in \Delta_1^+ }^{} \left( E_\alpha \otimes E_{-\alpha}  -  E_{-\alpha} \otimes E_{\alpha}  \right)  \delta(x -y) \\
 &  = \frac{1}{2\pi i }  \int_{\gamma_0^+} d \lambda\; \sum_{\alpha\in \Delta_1^+ } \left(   e_{ \alpha}^{+}(x,t,\lambda)\otimes e_{- \alpha}^{+}(y,t,\lambda)  -
 e_{ -\alpha}^{-}(x,t,\lambda)\otimes e_{ \alpha}^{-}(y,t,\lambda)    \right) \\
&+ \sum_{k=1}^{n} \left(\Res_{\lambda= \lambda_{k}}\,G_1^{+}(x,y,\lambda) \right).
\end{split}\end{equation}
The first integral above gives the contribution of the continuous spectrum of multiplicity 4. The  sum corresponds to the contribution of the discrete eigenvalues from the lacuna $[-\rho, \rho]$.

In Section 4 analyzing the Wronskians we showed that there are two sets of squared solutions that are responsible for the
mapping between the potential and the scattering data. The second set of squared solutions also have the completeness property. We outline the proof of this fact below.
Again we apply the contour integration method, but now the Green function will be different:
\begin{equation}\label{eq:G40'}\begin{aligned}
G^{\pm,\prime}(x,y,\lambda) &= \theta(x-y)G^{\pm,\prime}_1(x,y,\lambda) - \theta(y-x) G^{\pm,\prime}_2(x,y,\lambda), \qquad \lambda \in \gamma^\pm \cup \gamma_\infty^\pm, \\
G_1^{\pm ,\prime}(x,y,\lambda)& = \sum_{\alpha\in \Delta_1^+ }  e_{\pm \alpha}^{\pm,\prime}(x,t,\lambda)\otimes e_{\mp \alpha}^{\pm,\prime}(y,t,\lambda) .
\end{aligned}\end{equation}
We consider the integral
\begin{equation}\begin{split}\label{contour_Int'}
 \mathcal{I}' &=
\frac{1}{2\pi i } \left( \oint_{\gamma^+} G^{+,\prime}(x,y,\lambda) d \lambda \right)  = \sum_{k=1}^{n} \left(\Res_{\lambda= \lambda_{k}}\,G^{+,\prime}(x,y,\lambda)\right) .
\end{split}\end{equation}
The residues are taken at the points of the discrete spectrum $\lambda_k$.

Skipping the details, we formulate the alternative completeness relation:
\begin{equation}\label{eq:CR'}\begin{split}
&\sum_{\alpha\in \Delta_1^+ }^{} \left( E_\alpha \otimes E_{-\alpha}  -  E_{-\alpha} \otimes E_{\alpha}  \right)  \delta(x -y) \\
 &  = \frac{1}{2\pi i }  \int_{\gamma_0^+} d \lambda\; \sum_{\alpha\in \Delta_1^+ } \left(   e_{ \alpha}^{+,\prime}(x,t,\lambda)\otimes e_{- \alpha}^{+,\prime}(y,t,\lambda)  -
 e_{ -\alpha}^{-,\prime}(x,t,\lambda)\otimes e_{ \alpha}^{-,\prime}(y,t,\lambda)    \right) \\
&+ \sum_{k=1}^{n} \left(\Res_{\lambda= \lambda_{k}}\,G_1^{+,\prime}(x,y,\lambda) \right)  .
\end{split}\end{equation}
Like in the first completeness relation (\ref{eq:CR}), the integral above gives the contribution of the continuous spectrum (of multiplicity 4). The sum corresponds to the contribution of the discrete eigenvalues from the lacuna $[-\rho, \rho]$.


\section{Generalized Fourier transforms and MNLS hierarchy with CBC}

\subsection{Expansion of generic functions}

Using the completeness relations one can expand any generic
element $X(x) $ of the phase space $ \mathcal{ M} $ over  the complete sets of ``squared solutions''. In this section
we explain how this can be done.  We remind that $X(x) $ is a generic element of $\mathcal{M}_{\rm reg} $ if it belongs to the image
of $\ad_J$ and its coefficients  fall off fast enough for $|x|\to\infty  $. Obviously  $X(x)$ can be written down in
the form:
\begin{equation}\label{eq:4.4a}\begin{split}
X(y) = \sum_{\alpha \in \Delta_1^+}^{} \left( X_\alpha (y) E_\alpha + X_{-\alpha} (y) E_{-\alpha } \right), \qquad
[J, X(y)] = \sum_{\alpha \in \Delta_1^+}^{} \left( X_\alpha (y) E_\alpha - X_{-\alpha} (y) E_{-\alpha } \right).
\end{split}\end{equation}
Let us now multiply the left hand side of (\ref{eq:CR}) by $\openone \otimes X(y)$, integrate over $dy$ and
take the Killing form on the second entries in each of the elements of the tensor product.
Due to the $\delta(x-y)$ the integration is easily done. We briefly outline the evaluation of the Killing
form:
\begin{equation}\label{eq:1XPi}\begin{split}
 \langle \Pi , (\openone \otimes [J,X(x)]) \rangle_2 &= X(x), \qquad  \langle ( [J,X(x)]  \otimes \openone) ,\Pi  \rangle_1 = -X(x),
\end{split}\end{equation}
where $\langle \cdot, \cdot \rangle_2 $ (resp.$\langle \cdot, \cdot \rangle_1 $) means that we applying the Killing form to the
second (resp. to the first) element  to each  term of the tensor products. 

Now, we multiply the right hand side of (\ref{eq:CR'}) on the right by $ \bbbone  \otimes [J, X(y)]$, integrate over $dy$
and take $\langle \cdot, \cdot \rangle_2$. Let us show how a typical term in the right hand side can be calculated:
\begin{equation}\label{eq:Xx}\begin{split}
\int_{-\infty}^{\infty} dy\; \left\langle  e_{ \alpha}^{+}(x,t,\lambda)\otimes e_{- \alpha}^{+}(y,t,\lambda) ,\openone \otimes [J, X(y)] \right\rangle_2
= e_{ \alpha}^{+}(x,t,\lambda) \biglb e_{- \alpha}^{+}(x,t,\lambda), X(x) \bigrb.
\end{split}\end{equation}
Thus, we find that a generic function $X(x)$ as in (\ref{eq:4.4a}) can be expanded over the squared solutions. The result is:
\begin{equation}\label{eq:Xx0}\begin{split}
 & X(x) = \frac{1}{2\pi i }  \int_{\gamma_0^+} d \lambda\; \sum_{\alpha\in \Delta_1^+ } \left(  e_{ \alpha}^{+}(x,t,\lambda) \biglb e_{- \alpha}^{+}(x,t,\lambda), X(x) \bigrb  -
e_{ -\alpha}^{-}(x,t,\lambda)\biglb e_{ \alpha}^{-}(x,t,\lambda) , X(x) \bigrb   \right).
\end{split}\end{equation}
In other words, the expansion coefficients of $X(x)$ over the squared solutions $e_{\pm \alpha}^{\pm}(x,t,\lambda)$ are provided by the skew-scalar products
$\biglb e_{ \mp \alpha}^{\mp}(x,t,\lambda) , X(x) \bigrb $.

Analogously, we can multiply (\ref{eq:CR}) on the left by $[J, X(x)] \otimes \openone $, take $\langle \cdot, \cdot \rangle_1 $ and
integrate over $y $. This leads to the alternative expansion of $X(x) $ over the system $e_{ \mp\alpha}^{\pm}(x,t,\lambda) $, which runs as follows:
\begin{equation}\label{eq:Xx'}\begin{split}
 &  X(x) =  \frac{1}{2\pi i }  \int_{\gamma_0^+} d \lambda\; \sum_{\alpha\in \Delta_1^+ } \left(  e_{-\alpha}^{+}(x,t,\lambda) \biglb e_{\alpha}^{+}(x,t,\lambda), X(x) \bigrb  -
e_{ \alpha}^{-}(x,t,\lambda)\biglb e_{ -\alpha}^{-}(x,t,\lambda) , X(x) \bigrb   \right)
\end{split}\end{equation}

Applying the same technique to the second completeness relation (\ref{eq:CR'}) we obtain two more expansions of $X(x)$:
\begin{equation}\label{eq:Xx0'}\begin{split}
 & X(x) =  \frac{1}{2\pi i }  \int_{\gamma_0^+} d \lambda\; \sum_{\alpha\in \Delta_1^+ } \left(  e_{ \alpha}^{+,\prime}(x,t,\lambda) \biglb e_{- \alpha}^{+,\prime}(x,t,\lambda), X(x) \bigrb  -
e_{ -\alpha}^{-,\prime}(x,t,\lambda)\biglb e_{ \alpha}^{-,\prime}(x,t,\lambda) , X(x) \bigrb   \right)
\end{split}\end{equation}
and
\begin{equation}\label{eq:Xx0''}\begin{split}
 &  X(x) =  \frac{1}{2\pi i }  \int_{\gamma_0^+} d \lambda\; \sum_{\alpha\in \Delta_1^+ } \left(  e_{-\alpha}^{+,\prime }(x,t,\lambda) \biglb e_{\alpha}^{+,\prime }(x,t,\lambda), X(x) \bigrb  - e_{ \alpha}^{-,\prime }(x,t,\lambda)\biglb e_{ -\alpha}^{-,\prime }(x,t,\lambda) , X(x) \bigrb   \right)
\end{split}\end{equation}

For the vanishing boundary conditions and $X(x) = Q(x)$ one can express all expansion coefficients (i.e, all skew-scalar products) in terms of the
scattering data using the Wronskian relations, see e.g. \cite{Basic, ContM}. However for CBC the regularized Wronskian relations   derived above
allow us to use $X(x) = Q_x(x)$ and different skew-scalar product $\biglb \cdot, \cdot \bigrb_0$.

\begin{lemma}\label{lem:2}
A. A necessary and sufficient condition for  the function $X(x)=0$ is that all expansion coefficients in the right hand side of eq. (\ref{eq:Xx}):
\begin{equation}\label{eq:thXa0}\begin{aligned}
  \biglb e_{\mp \alpha}^{\pm}(x,t,\lambda), X(x) \bigrb &=0, \quad \alpha\in \Delta_1^+,
\end{aligned}\end{equation}

B. A necessary and sufficient condition for  the function $X(x)=0$ is that all expansion coefficients in the right hand side of eq. (\ref{eq:Xx'}):
\begin{equation}\label{eq:thXb0}\begin{aligned}
  \biglb e_{\pm \alpha}^{\pm}(x,t,\lambda), X(x) \bigrb &=0, \quad \alpha\in \Delta_1^+,
\end{aligned}\end{equation}

C. A necessary and sufficient condition for  the function $X(x)=0$ is that all expansion coefficients in the right hand side of eq. (\ref{eq:Xx0}):
\begin{equation}\label{eq:thXc0}\begin{aligned}
  \biglb e_{\mp \alpha}^{\pm,\prime}(x,t,\lambda), X(x) \bigrb &=0, \quad \alpha\in \Delta_1^+,
\end{aligned}\end{equation}

D. A necessary and sufficient condition for  the function $X(x)=0$ is that all expansion coefficients in the right hand side of eq. (\ref{eq:Xx0'}):
\begin{equation}\label{eq:thXd0}\begin{aligned}
  \biglb e_{\pm \alpha}^{\pm,\prime}(x,t,\lambda), X(x) \bigrb &=0, \quad \alpha\in \Delta_1^+.
\end{aligned}\end{equation}

\end{lemma}

\begin{proof} A. Let the function $ X(x) $ be such that all the expansion coefficients in (\ref{eq:thXa0}) vanish. Then we insert them into the right hand side of the expansion (\ref{eq:Xx}) and find $X(x) =0$. The inverse statement follows from the fact that if we insert $X(x)=0$ in the expansion coefficients in (\ref{eq:thXa0}) we find that they all vanish.

The other statements of the theorem are proved analogously.

\end{proof}

\subsection{Expansions of $Q_x(x) $.}\label{ssec:4.1}
Let us now expand $Q_x$ over the squared solutions. We repeat the logic of the calculations from the previous subsection.
\begin{equation}\label{eq:1QxPi}\begin{split}
Q_y(y) = \sum_{\alpha \in \Delta_1^+}^{} \left( q_{y,\alpha} (y) E_\alpha + q_{y, -\alpha} (y) E_{-\alpha } \right), \qquad
\ad_J^{-1} Q_y(y) = \sum_{\alpha \in \Delta_1^+}^{} \left( q_{y,\alpha} (y) E_\alpha - q_{y,-\alpha} (y) E_{-\alpha } \right).
\end{split}\end{equation}
Let us now multiply the left-hand side of (\ref{eq:CR}) by $\openone \otimes Q_y(y)$, integrate over $dy$ and
take the Killing form on the second entries in each of the elements of the tensor product.
Again, because of $\delta(x-y)$, the integration is easily done. Now the evaluation of the Killing form gives somewhat different result:
\begin{equation}\label{eq:PiQx0}\begin{split}
 \langle \Pi , (\openone \otimes Q_x(x)]) \rangle_2 &= \ad_J^{-1} Q_x(x), \qquad  \langle ( Q_x(x)]  \otimes \openone) ,\Pi  \rangle_1 = - \ad_J^{-1}Q_x(x),
\end{split}\end{equation}

Now, we multiply the right hand side of (\ref{eq:CR}) on the right by $ \bbbone  \otimes Q_y(y)$, integrate over $dy$
and take $\langle \cdot, \cdot \rangle_2$. Let us show how a typical term in the right hand side can be calculated:
\begin{equation}\label{eq:ealQx}\begin{split}
\int_{-\infty}^{\infty} dy\; \left\langle  e_{ \alpha}^{+}(x,t,\lambda)\otimes e_{- \alpha}^{+}(y,t,\lambda) ,\openone \otimes [J, \ad_j^{-1}Q_y(y)] \right\rangle_2
= e_{ \alpha}^{+}(x,t,\lambda) \biglb e_{- \alpha}^{+}(x,t,\lambda), Q_x(x) \bigrb_0.
\end{split}\end{equation}
Thus, we find that the function $Q_x(x)$  can be expanded over the squared solutions. The result is:
\begin{equation}\label{eq:adQx}\begin{split}
 & \ad_J^{-1}Q_x(x) =  \frac{1}{2\pi i }  \int_{\gamma_0} d \lambda\; \sum_{\alpha\in \Delta_1^+ } \left(  e_{ \alpha}^{+}(x,t,\lambda) \biglb e_{- \alpha}^{+}(x,t,\lambda), Q_x(x) \bigrb_0  -
e_{ -\alpha}^{-}(x,t,\lambda)\biglb e_{ \alpha}^{-}(x,t,\lambda) , Q_x(x) \bigrb_0   \right)
\end{split}\end{equation}
In other words, the expansion coefficients of $\ad_J^{-1} Q_x(x)$ over the squared solutions $e_{\pm \alpha}^{\pm}(x,t,\lambda)$ are provided by the skew-scalar products
$\biglb e_{ \mp \alpha}^{\mp}(x,t,\lambda) , Q_x(x) \bigrb_0 $.

Analogously, we can multiply (\ref{eq:CR}) on the left by $\ad_J^{-1} Q_x(x)] \otimes \openone $, take $\langle \cdot, \cdot \rangle_1 $ and
integrate over $y $. This leads to the alternative expansion of $\ad(J^{-1} (x) $ over the system $e_{ \mp\alpha}^{\pm}(x,t,\lambda) $, which runs as follows:
\begin{equation}\label{eq:adQx0}\begin{split}
 &  \ad_J^{-1} Q_x(x) \\
 &=  \frac{1}{2\pi i }  \int_{\gamma_0} d \lambda\; \sum_{\alpha\in \Delta_1^+ } \left(  e_{-\alpha}^{+,\prime}(x,t,\lambda) \biglb e_{\alpha}^{+,\prime}(x,t,\lambda), Q_x(x) \bigrb_0  - e_{ \alpha}^{-,\prime}(x,t,\lambda)\biglb e_{ -\alpha}^{-,\prime}(x,t,\lambda) , Q_x(x) \bigrb_0   \right) .
\end{split}\end{equation}

Now we remember the Wronskian relations (\ref{eq:9.4}) and replace in formulae (\ref{eq:Xx}) and (\ref{eq:Xx0}) the skew-scalar products by the
scattering data:
\begin{equation}\label{eq:adQxtau}\begin{split}
 & \ad_J^{-1}Q_x(x) \\
 &=  \frac{1}{2\pi }  \int_{\gamma_0} d \lambda\; \sum_{\alpha\in \Delta_1^+ } \alpha(\mathcal{J}(\lambda)) \left(  e_{ \alpha}^{+}(x,t,\lambda) \tau_{\alpha}^+(t,\lambda) + e_{ -\alpha}^{-}(x,t,\lambda) \tau_{\alpha}^-(t,\lambda)   \right) .
 \end{split}\end{equation}
and
\begin{equation}\label{eq:adQxrho}\begin{split}
  & \ad_J^{-1}Q_x(x) =  \frac{1}{2\pi }  \int_{\gamma_0} d \lambda\; \sum_{\alpha\in \Delta_1^+ } \alpha(\mathcal{J}(\lambda)) \left(  e_{ \alpha}^{+,\prime}(x,t,\lambda) \rho_{\alpha}^-(t,\lambda) + e_{ -\alpha}^{-,\prime}(x,t,\lambda) \rho_{\alpha}^+(t,\lambda)   \right) .
\end{split}\end{equation}

\subsection{Expansions of $\ad_J^{-1} \delta Q(x) $.}\label{ssec:4.2}
Now we choose $X(x)$ to be $\ad_J^{-1} \delta Q(x)$ and obtain:
\begin{equation}\label{eq:adJdQx}\begin{split}
 &  \ad_J^{-1}\delta Q(x)  \\
& =  \frac{1}{2\pi i }  \int_{\gamma_0} d \lambda\; \sum_{\alpha\in \Delta_1^+ } \left(  e_{-\alpha}^{+}(x,t,\lambda) \biglb e_{\alpha}^{-}(x,t,\lambda), \ad_J^{-1} \delta Q(x) \bigrb - e_{ \alpha}^{-}(x,t,\lambda)\biglb e_{ -\alpha}^{+}(x,t,\lambda) , \ad_J^{-1}\delta Q(x) \bigrb  \right) ,
\end{split}\end{equation}
and
\begin{equation}\label{eq:adJdQx'}\begin{split}
 &  \ad_J^{-1}\delta Q(x)  \\
& =  \frac{1}{2\pi i }  \int_{\gamma_0} d \lambda\; \sum_{\alpha\in \Delta_1^+ } \left(  e_{-\alpha}^{+,\prime}(x,t,\lambda) \biglb e_{\alpha}^{- ,\prime}(x,t,\lambda), \ad_J^{-1} \delta Q(x) \bigrb - e_{ \alpha}^{-,\prime}(x,t,\lambda)\biglb e_{ -\alpha}^{+,\prime}(x,t,\lambda) , \ad_J^{-1}\delta Q(x) \bigrb  \right) .
\end{split}\end{equation}

Using  the Wronskian relations (\ref{eq:12.5'}) and replace in formulae (\ref{eq:adJdQx}) by the variations of the scattering data:
\begin{equation}\label{eq:adJdQx0}\begin{split}
 \ad_J^{-1} \delta Q(x) &=  \frac{1}{2\pi }  \int_{\gamma_0} d \lambda\; \sum_{\alpha\in \Delta_1^+ } \left( e_{ \alpha}^{+}(x,t,\lambda) \delta\tau_{\alpha}^+(t,\lambda) -
e_{ -\alpha}^{-}(x,t,\lambda) \delta\tau_{\alpha}^-(t,\lambda)   \right) .
\end{split}\end{equation}
from (\ref{eq:adJdQx0}) and replace in formulae (\ref{eq:Xx0'}) by the
\begin{equation}\label{eq:addQx}\begin{split}
 \ad_J^{-1} \delta Q(x) &=  \frac{1}{2\pi }  \int_{\gamma_0} d \lambda\; \sum_{\alpha\in \Delta_1^+ } \left( e_{ \alpha}^{+,\prime}(x,t,\lambda) \delta \rho_{\alpha}^-(t,\lambda) - e_{ \alpha}^{-,\prime }(x,t,\lambda) \delta \rho_{\alpha}^+(t,\lambda)   \right) .
\end{split}\end{equation}

Let us assume now that the variation of $\delta Q(x,t)$ is due to the evolution of $Q$ according to the MNLS; in other words
$ i  \delta Q = i \frac{\partial Q}{ \partial t} \delta t$. The corresponding variations of $ \delta\tau_\alpha^\pm (t,\lambda)$, $ \delta\rho_\alpha^\pm (t,\lambda)$ are evaluated at the end of Section 4:
\begin{equation}\label{eq:adJdQx0'}\begin{split}
 i \ad_J^{-1} \frac{\partial Q(x)}{ \partial t} \delta t  &= \frac{i}{2\pi }  \int_{\gamma_0} d \lambda\; \sum_{\alpha\in \Delta_1^+ } \delta t
 \left( e_{ \alpha}^{+}(x,t,\lambda) \frac{\partial \tau_{\alpha}^+}{ \partial t} - e_{ -\alpha}^{-}(x,t,\lambda) \frac{\partial \tau_{\alpha}^-}{ \partial t}  \right) ;
\end{split}\end{equation}
from (\ref{eq:adJdQx0'}) and replace in formulae (\ref{eq:Xx0'}) by the
\begin{equation}\label{eq:addQxA}\begin{split}
i \ad_J^{-1} \frac{\partial Q(x)}{ \partial t}\delta t  &=  \frac{i}{2\pi }  \int_{\gamma_0} d \lambda\; \sum_{\alpha\in \Delta_1^+ } \delta t \left( e_{ \alpha}^{+,\prime} (x,t,\lambda) \frac{\partial \rho_{\alpha}^-}{ \partial t} - e_{ \alpha}^{-,\prime }(x,t,\lambda) \frac{\partial \rho_{\alpha}^+}{ \partial x }   \right) .
\end{split}\end{equation}

\subsection{The hierarchy of MNLS with CBC}

Next we the theorem about the main series of MNLS with CBC. To this end we will use the recursion operator $\Lambda$ (see Section 5)
acting on $\ad_J^{-1} Q_x$ and the expansions over the squares solutions in the previous Section. A generic member of this hierarchy is (recall that $\ad_J^{-1} =\ad_J$):
\begin{equation}\label{eq:mnls1}\begin{split}
  \ad_J^{-1} \frac{\partial Q}{ \partial t } - \Lambda_{\epsilon}^{p} \ad_J^{-1}\frac{\partial Q }{ \partial x } =0.
\end{split}\end{equation}
Obviously for $p=1$ we get the MNLS with CBC.
In what follows we will need the recursion operator $\Lambda$ for which the squared solutions are eigenfunctions, namely:
\begin{equation}\label{eq:Lam}\begin{split}
 \Lambda (e_\alpha^+(x,\lambda) - e_{-\alpha}^- (x,\lambda)) = \lambda (e_\alpha^+(x,\lambda) - e_{-\alpha}^- (x,\lambda)), \qquad \alpha \in \Delta_1^+.
\end{split}\end{equation}

\begin{theorem}\label{thm:1}
 Let $Q(x,t)$ be a smooth function such that $Q(x,t) - Q_+$ is a Schwartz type function for $x>0$ and  $Q(x,t) - Q_-$ ia a Schwartz type function
 for $x<0$;  as a consequence $\frac{\partial Q}{ \partial x }$ will be a  Schwartz type function for all $x$. Then: (i) if $Q(x,t)$
satisfies eq. (\ref{eq:mnls1}) with $p\geq 2$ then the minimal sets of scattering data $\mathcal{T}_1$  and  $\mathcal{T}_2$ (\ref{eq:scattdata})
of the corresponding Lax operator $L$  will satisfy the following linear evolution equations:
\begin{equation}\label{eq:Tau0}\begin{split}
& i\frac{\partial \tau_{\alpha}^\pm}{ \partial t}  \pm \lambda^{p} \alpha (\mathcal{J}(\lambda)) \tau_{\alpha}^\pm(t, \lambda) =0, \qquad \alpha\in \Delta_1^+
\end{split}\end{equation}
or
\begin{equation}\label{eq:Rho0}\begin{split}
& i\frac{\partial \rho_{\alpha}^\pm}{ \partial t}  \pm \lambda^{p} \alpha (\mathcal{J}(\lambda)) \rho_{\alpha}^\pm(t, \lambda) =0, \qquad \alpha\in \Delta_1^+.
\end{split}\end{equation}

(ii) if the minimal sets of scattering data $\mathcal{T}_1$  and  $\mathcal{T}_2$  (\ref{eq:scattdata}) satisfy the linear evolution equations (\ref{eq:Tau0}) and (\ref{eq:Rho0}) respectively, then $Q(x,t)$ satisfies the NLEE (\ref{eq:mnls1}).
\end{theorem}

\begin{proof}

Using the generalized Fourier transforms we are able to derive the expansions of the left hand side of eq. (\ref{eq:mnls1}) as follows:
Using eqs. (\ref{eq:mnls1}) and (\ref{eq:adJdQx0}) we get:
\begin{multline}\label{eq:adJdQx0B}
  \ad_J^{-1} \frac{\partial Q}{ \partial t} - \Lambda^{p} \ad_J^{-1}\frac{\partial Q }{ \partial x } = \frac{1}{2\pi }\int_{\gamma_0} d \lambda\; \sum_{\alpha\in \Delta_1^+ }
 \left( e_{ \alpha}^{+}(x,t,\lambda) P_\alpha^+ (x,t,\lambda) - e_{ -\alpha}^{-}(x,t,\lambda) P_\alpha^- (x,t,\lambda) \right) ,
\end{multline}
where
\begin{equation}\label{eq:Tau1}\begin{split}
P_\alpha^\pm (x,t,\lambda) &= i\frac{\partial \tau_{\alpha}^\pm}{ \partial t}  \pm \lambda^{p} \alpha (\mathcal{J}(\lambda)) \tau_{\alpha}^\pm(t, \lambda).
\end{split}\end{equation}
Next we make use of Lemma \ref{lem:2} which means that the expansion coefficients (\ref{eq:Tau0}) must all vanish. Thus we proved that if $Q(x,t)$ satisfies
the NLEE (\ref{eq:mnls1}) then the minimal set of scattering data $\mathcal{T}_1$ (\ref{eq:scattdata}) satisfies eq. (\ref{eq:Tau0})

From the second type of generalized Fourier transform (\ref{eq:adQxrho}) and (\ref{eq:addQxA}) we get:
\begin{multline}\label{eq:adJQt}
 \ad_J^{-1} \frac{\partial Q}{ \partial t} - \Lambda^{p} \ad_J^{-1}\frac{\partial Q }{\partial x } = \frac{1}{2\pi }  \int_{\gamma_0} d \lambda\; \sum_{\alpha\in \Delta_1^+ }
 \left( e_{ \alpha}^{+}(x,t,\lambda) R_\alpha^+ (x,t,\lambda) - e_{ -\alpha}^{-}(x,t,\lambda) R_\alpha^- (x,t,\lambda) \right) .
 \end{multline}
where
\begin{equation}\label{eq:Rho1}\begin{split}
R_\alpha^\pm (x,t,\lambda) &= i\frac{\partial \rho_{\alpha}^\pm}{ \partial t}  \pm \lambda^{p} \alpha (\mathcal{J}(\lambda)) \rho_{\alpha}^\pm(t, \lambda),
\end{split}\end{equation}

Using again Lemma \ref{lem:2} we prove the equivalence of the NLEE (\ref{eq:mnls1}) and the linear set of evolution equations (\ref{eq:Rho0}).

The inverse statement of the theorem follows again from Lemma \ref{lem:2}.
\end{proof}

\section{Conclusions and open problems}

An important trend in the study of the MNLS equations with CBC is related to their Hamiltonian properties and hierarchies.
We intend to address this aspect in our future publications.
Another aspect, which we intend to study, is the MNLS with CBC for simple Lie algebras of higher ranks. These equations may
be related to BEC models of spin higher than 2. We expect that the continuous spectrum of the corresponding Lax operators $L$
might have continuous spectrum with three or more different multiplicities and 6 or more end points.

Also, we used only one of the possible involutions related to the choice of $\varepsilon$. The equations obtained with the other involution also have physical applications as BEC models.

For the scalar cases, i.e. for the Lax operators related to $sl(2)$ the completeness of the squared solutions can also be derived and this makes possible the description of the hierarchy of NLS with CBC . In this case the derivation of the symplectic basis of squared solutions should also be possible, which would allow us to obtain the mapping from $\ad_J^{-1} Q_x$ to the action angle variables of NLS with CBC , see \cite{GKh1, GKh2} and compare the results with \cite{VG-PK-78} and \cite{ZaMa*74bR}.

The next important problem is to describe the structure of the discrete eigenvalues. This will allow us to get the
contributions of the two types of discrete eigenvalues to the completeness relations. In addition we will be
able to apply the dressing Zakharov-Shabat method  \cite{ZSh1, ZSh2} and derive the corresponding soliton solutions.

Another rather difficult problem is related to the analysis of the interactions between dark solitons. For example, it is well known, that the interaction of the bright Manakov solitons in adiabatic approximation is described by the complex Toda chain, see
\cite{48, GBS-05, GeTo} and the references therein. The adiabatic approximation is an effective tool to take into account also
various perturbations, see \cite{VG-NA-09b, VG-09b}.
It could be interesting to analyze, following \cite{GeRa*23} soliton gas of dark solitons.
Besides, a detailed analysis of the behavior of the scattering data at the end-points of the spectrum is also important to do
for both type of involutions  \cite{Kuznet, Pelin}. This would allow us to understand the process of soliton creation and their
possible instabilities.

A natural generalization is to study the MNLS related to  $sp(2r)$ with $r\geq 3$:
\begin{equation}\label{eq:spr}\begin{split}
U_{\pm}(\lambda) & = Q_\pm - \lambda J =  \sum_{k=1}^{r} \left( q_k^\pm E_{2e_k} - q_k^{\pm,*} E_{- 2e_k } \right), \qquad
 J = \sum_{j=1}^{r} H_j.
\end{split}\end{equation}
What one can encounter more general configurations when for some
special choice of $Q_\pm$  the characteristic polynomial can be factorized:
\begin{equation}\label{eq:cp}\begin{split}
 P(z,\lambda) = \prod_{s=1}^{r} (z^2 - z_s^2(\lambda)), \qquad z_s(\lambda) = \sqrt{\lambda^2 -\rho_s^2}.
\end{split}\end{equation}
In this case, we will be dealing with MNLS with and $r$ chemical potentials. These systems will have $r$ types of
soliton solutions and $r$ pairs of end points.

Note that the corresponding MNLS for $r=3$ would correspond to spin-2 BEC. However, for the generic choice of $Q_\pm$ one might obtain higher genus curves. More general Lax operators have been reported in \cite{Ger3}.

Another open problem is the detailed analysis of the spectral data at the end of the spectra,
for $\lambda \to \pm \rho$. For the scalar NLS with CBC this has been studied in detail in \cite{FaTa}.

 Our final comment here concerns the well known fact that the algebra $sp(4)$ is isomorphic to $so(5)$.
That leads to the equivalence between the corresponding  Lax pairs. Indeed, if we start with the Lax pair $[L_1, M_1]$
where $L_1$ and $M_1$ are related to $so(5)$ and then consider  their dual $L_2$ and $M_2$ from $sp(4)$. In fact the
typical representation of $sp(4)$ is equivalent to the spinor representation of $so(5)$. As a result the compatibility
condition $[L_2, M_2]=0$ must produce the same NLEE as $[L_1, M_1]=0$.  And of course this is easy to see for the case
of VBC. For CBC, however the situation is substantially different.  Indeed, in Section 2 above we demonstrated that for
$L_2$ we can specify CBC which are compatible with the symmetric space of C.I type. Imposing CBC for the operator $L_1$
leads to a qualitatively different situation. The characteristic polynomial for $L_1$ with CBC provides curve of genus 1,
see \cite{Ger2}.

\appendix

\section{Appendix: Cartan-Weyl basis of $sp(4)$} \label{A1}

Here we briefly describe Cartan-Weyl basis of the algebra $sp(4)$, see \cite{Helg, Bourb}. Our main aim is to fix up
the normalization  of the generators, which will be convenient for our calculations.

For convenience, following \cite{DriSok}, we also accept slightly different definition for the symplectic algebras:
\begin{equation}\label{eq:spd}\begin{split}
 sp(4): \qquad X+ S_0 X^T S_0^{-1} =0,  \qquad S_0^2 = -\openone, \qquad S_0 = \left(\begin{array}{cccc} 0 & 0 & 0 & 1 \\
  0 & 0 & -1 & 0 \\  0 & 1 & 0 & 0 \\  -1 & 0 & 0 & 0  \end{array}\right).
\end{split}\end{equation}
The root system of $sp(4)$ is:
\begin{equation}\label{eq:sproot}\begin{split}
\Delta \equiv \Delta_+ \cup (-\Delta_+), \qquad \Delta_+ = \{ e_1-e_2, e_1+e_2, 2e_1, 2e_2\} ,
\end{split}\end{equation} where $\{e_1,e_2\}$ is the standard Cartesian basis in two dimensions.
The set of simple roots is
\begin{equation}\label{eq:simpr}\begin{split}
 \alpha_1= e_1-e_2, \qquad \alpha_2 = 2e_2.
\end{split}\end{equation}
The Cartan-Weyl generators in the typical representation are as follows:
\begin{equation}\label{eq:Ealf}\begin{aligned}
E_{\alpha_1} & = \frac{1}{\sqrt{2}}\left(\begin{array}{cccc} 0 & 1 & 0 & 0 \\  0 & 0 & 0 & 0 \\  0 & 0 & 0 & -1 \\  0 & 0 & 0 & 0  \end{array}\right), &\;
E_{e_1+e_2}  & = \frac{1}{\sqrt{2}} \left(\begin{array}{cccc} 0 & 0 & 1 & 0 \\  0 & 0 & 0 & -1 \\  0 & 0 & 0 & 0 \\  0 & 0 & 0 & 0  \end{array}\right), \\
E_{2e_1}  & = \left(\begin{array}{cccc} 0 & 0 & 0 & 1 \\  0 & 0 & 0 & 0 \\  0 & 0 & 0 & 0 \\  0 & 0 & 0 & 0  \end{array}\right), &\;
E_{2e_2}  & = \left(\begin{array}{cccc} 0 & 0 & 0 & 0 \\  0 & 0 & 1 & 0 \\  0 & 0 & 0 & 0 \\  0 & 0 & 0 & 0  \end{array}\right), \\
H_1 & = \diag(1,0 ,0 ,-1), &\; H_2 & = \diag(0,1 ,-1 ,0), \qquad E_{-\alpha} = E_\alpha^T.
\end{aligned}\end{equation}
We introduce also the Cartan-Killing form $\langle X, Y \rangle$ which in the typical representation is equivalent to
\begin{equation}\label{eq:CK0}\begin{split}
 \langle X, Y \rangle = \tr (X.Y), \qquad X,Y \in sp(4).
\end{split}\end{equation}
With these definitions we have:
\begin{equation}\label{eq:kilEa}\begin{split}
 \langle E_\alpha , E_{-\beta} \rangle = \delta_{\alpha,\beta}, \quad \alpha, \beta \in\Delta_+; \qquad
 \langle H_k, H_p \rangle = \delta_{kp}.
\end{split}\end{equation}
Our MNLS is related to the C.I symmetric space corresponding to $sp(4)$. The Cartan evolution in this case is generated by
$J = \frac{1}{2}( H_1 +H_2)$.
The potential $Q(x,t)$ must be an element of $sp(4)$ that fills the image of the operator $\ad_J$. This means that
\begin{equation}\label{eq:Qx}\begin{split}
 Q(x,t) = \left(\begin{array}{cc} 0 & \q \\ -\q^\dag & 0 \end{array}\right), \quad \ad_J Q(x,t) \equiv [J, Q] =
  \left(\begin{array}{cc} 0 & \q \\ \q^\dag & 0 \end{array}\right), \quad \ad_J^{-1} Q(x,t) = \ad_J Q(x,t) .
\end{split}\end{equation}

\subsection*{Acknowledgements}

The authors thank Dr. A. Stefanov and Dr. T. Valchev for many useful discussions and two anonymous reviewers for carefully reading the manuscript and for their numerous valuable comments and suggestions.

\subsection*{Funding}
R.I. gratefully acknowledges the financial support of Taighde \' Eireann (Research Ireland) under Grant number 21/FFP-A/9150.

\subsection*{Conflicts of interest/Competing interests}

The authors have no conflicts of interest to declare that are relevant to the content of this article.

\subsection*{Data Availability Statement}

Data sharing is not applicable to this article, as no data sets were generated or analyzed during the current study.

\end{document}